\documentclass[acmsmall]{acmart}
\newcommand{\PaperLB}{34.3}
\newcommand{\PaperMC}{84.8}
\newcommand{\BinMiss}{0.138}
\newcommand{\McMiss}{0.210}
\newcommand{\BinMissLo}{0.117}
\newcommand{\BinMissHi}{0.210}
\newcommand{\DzBin}{99.3}
\newcommand{\DtBin}{57.3}
\newcommand{\DtFam}{27.8}
\newcommand{\DtMC}{9.0}
\newcommand{\DtCas}{5.9}
\newcommand{\DtLB}{0.57}

\newcommand{\AhLB}{5.32}
\newcommand{\AhMC}{37.1}
\newcommand{\LhBin}{96.4}
\newcommand{\NVariants}{26}
\newcommand{\VarMCmin}{3.3}
\newcommand{\VarMCmax}{100.0}
\newcommand{\VarMCmed}{9.6}
\newcommand{\VarLBmax}{5.14}
\newcommand{\VarBinLinear}{0.0}
\newcommand{\VarBinLog}{57.3}

\newcommand{\RunsLB}{0.28\,$\pm$\,0.25}
\newcommand{\RunsMC}{11.3\,$\pm$\,9.4}
\newcommand{\RegretPctLo}{0.06}
\newcommand{\RegretPctHi}{0.25}
\newcommand{\BeatLBlo}{99.0}
\newcommand{\BeatLBhi}{99.6}
\newcommand{\LBworseLo}{411}
\newcommand{\LBworseHi}{1,894}
\newcommand{\GranMatch}{94.3}
\newcommand{\NPareto}{672}
\newcommand{\NPool}{990}
\newcommand{\ParetoBinary}{273}
\newcommand{\ParetoFamily}{197}
\newcommand{\ParetoMulticlass}{188}
\newcommand{\ParetoCascade}{14}
\newcommand{\BoundaryCells}{231}
\newcommand{\TauJumpCells}{93}
\newcommand{\TauJumpModelSwitch}{19}
\newcommand{\TauJumpTotal}{97}
\newcommand{\TonBin}{28.1\,$\pm$\,1.1}
\newcommand{\TonFam}{48.2\,$\pm$\,3.4}
\newcommand{\TonMC}{6.1\,$\pm$\,4.7}
\newcommand{\TonCas}{17.6\,$\pm$\,0.7}
\newcommand{\TonLB}{0.00}
\newcommand{\XdGran}{47.1}
\newcommand{\XdFam}{55.6}
\newcommand{\XdCfg}{31.4}
\newcommand{\SpearLo}{0.84}
\newcommand{\SpearHi}{0.97}
\newcommand{\SpearTotal}{0.79}
\newcommand{\TonMcType}{0.60}
\newcommand{\UnswMcType}{0.16}
\newcommand{\TonBinMiss}{0.171}
\newcommand{\TonMcMiss}{0.264}
\newcommand{\UnswDeltaHalf}{0.52}
\newcommand{\GwUPoolBin}{44.0\,$\pm$\,24.7}
\newcommand{\GwUPoolFam}{40.7\,$\pm$\,25.3}
\newcommand{\GwTPoolBin}{28.1\,$\pm$\,1.1}
\newcommand{\GwUPyOneBin}{0.0\,$\pm$\,0.0}
\newcommand{\GwTPyOneBin}{0.6\,$\pm$\,0.9}
\newcommand{\GwUOrtOneBin}{0.0\,$\pm$\,0.0}
\newcommand{\GwTOrtOneBin}{0.9\,$\pm$\,0.2}
\newcommand{\GwUOrtKBin}{33.9\,$\pm$\,1.5}
\newcommand{\GwTOrtKBin}{15.8\,$\pm$\,1.1}
\newcommand{\GwUPyKBin}{15.9\,$\pm$\,9.2}
\newcommand{\GwTPyKBin}{13.4\,$\pm$\,0.9}
\newcommand{\GwUOrtTtBin}{6.0\,$\pm$\,0.5}
\newcommand{\GwTOrtTtBin}{7.0\,$\pm$\,1.1}
\newcommand{\GwUOrtOneFam}{81.7\,$\pm$\,1.0}
\newcommand{\GwTOrtOneMC}{24.8\,$\pm$\,20.9}
\newcommand{\GwTOrtOneFam}{63.5\,$\pm$\,22.9}
\newcommand{\GwLBmaxUtwo}{5.24}
\newcommand{\GwLBmaxUone}{6.62}
\newcommand{\GwLBmaxT}{0.00}
\newcommand{\BudUFourFam}{88.9}
\newcommand{\BudUOneFam}{88.2}
\newcommand{\BudTOneMC}{90.7}
\newcommand{\BudTOneBin}{6.0}
\newcommand{\BudTFourFam}{71.4}
\newcommand{\BudUFourN}{657}

\newcommand{\RfMcMBU}{137}
\newcommand{\RfMcRSSU}{273}
\newcommand{\PreBoneU}{1.52}
\newcommand{\PreOrtU}{0.033}

\newcommand{\RfMcMBT}{326}
\newcommand{\RfMcRSST}{650}
\newcommand{\PreBoneT}{0.74}
\newcommand{\PreOrtT}{0.037}

\newcommand{\OrtLrBin}{0.0044}
\newcommand{\OrtLrMc}{0.0047}
\newcommand{\OrtDtBin}{0.0031}
\newcommand{\OrtDtMc}{0.0032}
\newcommand{\OrtXgbBin}{0.0058}
\newcommand{\OrtXgbMc}{0.058}
\newcommand{\TimingCVmed}{1.0}
\newcommand{\TimingCVmax}{13.2}
\newcommand{\SizeCVmax}{0.75}
\newcommand{\OnnxAgreeMin}{0.9995}
\newcommand{\OnnxDpLgbMc}{0.017}
\newcommand{\OnnxDpLgbFam}{5.2\times10^{-4}}
\newcommand{\OnnxDpRest}{1.2\times10^{-5}}
\newcommand{\FrontFiveUNSWmin}{672}
\newcommand{\FrontFiveTonMin}{631}

\newcommand{\QwenRSS}{7.27}
\newcommand{\QwenLatOne}{4.64}

\newcommand{\JevReqZero}{3.4}

\newcommand{\JevReqFive}{33.0}

\newcommand{\RawBytes}{168}

\newcommand{\EceRaw}{0.092}
\newcommand{\EceIso}{0.026}
\newcommand{\EceRawR}{0.036}
\newcommand{\EceIsoR}{0.011}
\newcommand{\CalRawFam}{38.5}
\newcommand{\CalZeroFam}{46.3}
\newcommand{\CalLatFam}{15.6}

\newcommand{\CalLatBin}{60.7}
\newcommand{\CalRawFamR}{27.0}
\newcommand{\CalZeroFamR}{23.3}
\newcommand{\CalLatFamR}{4.5}

\newcommand{\CalLatBinR}{64.1}
\newcommand{\CalMcType}{0.31}
\newcommand{\CalMcTypeIso}{0.33}
\newcommand{\CalLBmax}{4.25}
\newcommand{\CalibMs}{0.00025}
\newcommand{\CalDetRaw}{0.919}
\newcommand{\CalDetIso}{0.643}
\newcommand{\ShotZAUC}{0.615\,$\pm$\,0.016}
\newcommand{\ShotZType}{0.000\,$\pm$\,0.000}
\newcommand{\ShotZDet}{0.496\,$\pm$\,0.031}
\newcommand{\ShotOAUC}{0.853\,$\pm$\,0.043}
\newcommand{\ShotOType}{0.036\,$\pm$\,0.023}
\newcommand{\ShotODet}{0.605\,$\pm$\,0.007}
\newcommand{\ShotTAUC}{0.873\,$\pm$\,0.033}
\newcommand{\ShotTType}{0.110\,$\pm$\,0.097}
\newcommand{\ShotTDet}{0.569\,$\pm$\,0.057}
\newcommand{\ShotFAUC}{0.848\,$\pm$\,0.018}
\newcommand{\ShotFType}{0.083\,$\pm$\,0.035}
\newcommand{\ShotFDet}{0.609\,$\pm$\,0.023}
\newcommand{\CovLBorig}{4.10}
\newcommand{\CovLBext}{0.55}
\newcommand{\CovParetoOrig}{645}
\newcommand{\CovParetoExt}{672}
\newcommand{\CovVarLBorig}{10.84}
\newcommand{\CovVarLBext}{5.14}
\newcommand{\CovRunsLBorig}{1.67\,$\pm$\,1.59}

\newcommand{\SlimUwinInf}{23.4}
\newcommand{\SlimUwinFour}{22.6}
\newcommand{\SlimUwinOne}{18.1}
\newcommand{\SlimUFamInf}{83.2}
\newcommand{\RefUFamInf}{81.3}
\newcommand{\SlimUFamFour}{78.5}
\newcommand{\RefUFamFour}{88.7}
\newcommand{\SlimUFamOne}{83.8}
\newcommand{\RefUFamOne}{87.9}
\newcommand{\SlimTwinInf}{99.3}
\newcommand{\SlimTMCInf}{73.3}
\newcommand{\RefTMCInf}{46.5}

\newcommand{\SlimTBinOne}{0.0}
\newcommand{\RefTBinOne}{6.7}

\newcommand{\SlimLBmax}{1.17}
\newcommand{\SlimBinMaxOne}{0.98}
\newcommand{\RfTenMcMBU}{13.4}
\newcommand{\RfTenMcMBT}{32.5}
\newcommand{\DtFprT}{0.060}
\newcommand{\DtTwelveFprT}{0.029}
\newcommand{\DtTypeT}{0.710}
\newcommand{\DtTwelveTypeT}{0.682}
\newcommand{\ArrHundredB}{10}
\newcommand{\ArrThousandB}{99}
\newcommand{\ArrTenKB}{948}
\newcommand{\SatSlowPy}{456}
\newcommand{\SatSlowOrt}{11,759}
\newcommand{\SatMedOrt}{122}
\newcommand{\BotBin}{0.0\,$\pm$\,0.0}
\newcommand{\BotFam}{91.0\,$\pm$\,1.9}

\newcommand{\BotLB}{0.00}
\newcommand{\BotBinBetter}{4}

\newcommand{\XdUBgran}{32.5}
\newcommand{\XdTBgran}{50.3}
\newcommand{\XdUBspearLo}{0.60}
\newcommand{\XdUBspearHi}{0.72}
\newcommand{\BotRows}{16{,}933{,}808}
\newcommand{\BotKept}{599{,}807}
\newcommand{\BotBenignPct}{0.30}
\newcommand{\BotTheft}{51}
\newcommand{\BotGwBinMax}{0.0}
\newcommand{\BotGwFamOrtOne}{86.0\,$\pm$\,11.0}

\newcommand{\EnOrtMinFour}{0.22}
\newcommand{\EnOrtMaxFour}{1.01}
\newcommand{\EnPyMinFour}{9}
\newcommand{\EnPyMaxFour}{42}
\newcommand{\EnPreFour}{0.21}
\newcommand{\EnPySatFour}{106}

\newcommand{\EnSlowFour}{12.4}

\newcommand{\EnIdleFour}{2.30}
\newcommand{\EnDpFour}{0.93}

\newcommand{\EnQwenFour}{53}

\newcommand{\EnOrtMinFive}{0.18}
\newcommand{\EnOrtMaxFive}{0.86}
\newcommand{\EnPyMinFive}{7}
\newcommand{\EnPyMaxFive}{33}
\newcommand{\EnPreFive}{0.18}
\newcommand{\EnPySatFive}{237}

\newcommand{\EnSlowFive}{5.5}

\newcommand{\EnIdleFive}{1.86}
\newcommand{\EnDpFive}{1.63}

\newcommand{\EnQwenFive}{41}

\newcommand{\EnXgbRatio}{3.0}
\newcommand{\EnLgbRatio}{3.6}
\newcommand{\EnLrDtPct}{1}

\newcommand{\EnPyOrtRatio}{29}
\newcommand{\EnPwLrBin}{5.7}
\newcommand{\EnPwPctLrBin}{0.2}

\newcommand{\EnPwXgbBin}{15}

\newcommand{\EnPwXgbFine}{112}
\newcommand{\EnPwPctXgbFine}{4.9}

\newcommand{\EnSatXgbFine}{5,623}
\newcommand{\EnPwLgbFine}{133}
\newcommand{\EnPwPctLgbFine}{5.8}

\newcommand{\EnSatLgbFine}{4,467}

\newcommand{\EnLifeLrBin}{0.25}
\newcommand{\EnLifeXgbBin}{0.63}
\newcommand{\EnLifeXgbFine}{4.6}
\newcommand{\EnLifeLgbFine}{5.5}
\newcommand{\EnLifeRfFine}{2.0}
\newcommand{\EnLifeXgbFineFive}{6.0}

\newcommand{\EnLrBatchGain}{38}

\newcommand{\EnMapBinHund}{0.0}
\newcommand{\EnMapFamHund}{70.6}

\newcommand{\EnMapBinThou}{0.3}
\newcommand{\EnMapFamThou}{87.7}

\newcommand{\EnMapBinTenk}{13.4}
\newcommand{\EnMapFamTenk}{82.5}

\newcommand{\EnFamMinU}{76.0}
\newcommand{\EnFamMaxU}{90.8}
\newcommand{\EnFamMinT}{67.5}
\newcommand{\EnFamMaxT}{77.1}
\newcommand{\EnBinMaxU}{16.4}
\newcommand{\EnBinMaxT}{17.5}
\newcommand{\EnLBmax}{0.16}

\newcommand{\EnMeasIdleSd}{4}

\newcommand{\EnMeasLoad}{5.26}
\newcommand{\EnMeasNseg}{108}
\newcommand{\EnMeasReps}{3}
\newcommand{\EnMeasNmod}{36}
\newcommand{\EnMeasDpMin}{0.51}
\newcommand{\EnMeasDpMed}{0.55}
\newcommand{\EnMeasDpMax}{0.64}
\newcommand{\EnMeasDpLrDt}{0.52}
\newcommand{\EnMeasDpXgb}{0.64}
\newcommand{\EnMeasDpRho}{0.79}
\newcommand{\EnMeasFamP}{1.5\times10^{-5}}
\newcommand{\EnMeasGranP}{0.46}
\newcommand{\EnMeasSlowOne}{14.1}
\newcommand{\EnMeasSlowTt}{5.9}
\newcommand{\EnMeasSlowTk}{4.6}
\newcommand{\EnMeasSlowOneLo}{9.1}
\newcommand{\EnMeasSlowOneHi}{24.7}
\newcommand{\EnMeasRatio}{0.70}
\newcommand{\EnMeasRatioLo}{0.42}
\newcommand{\EnMeasRatioHi}{1.26}
\newcommand{\EnMeasRho}{0.98}

\newcommand{\EnLifeCore}{19}
\newcommand{\EnMapFamThouOne}{90.8}

\newcommand{\EnMeasLoadFive}{5.86}
\newcommand{\EnMeasNinterpFive}{3}
\newcommand{\EnPlatStepFive}{0.59}
\newcommand{\EnPlatSecFive}{5.1}
\newcommand{\EnPlatLifeFive}{24}
\newcommand{\EnMeasDpMinFive}{1.41}
\newcommand{\EnMeasDpMedFive}{1.53}
\newcommand{\EnMeasDpMaxFive}{1.85}

\newcommand{\EnMeasFamPFive}{4.1\times10^{-5}}
\newcommand{\EnMeasGranPFive}{0.68}
\newcommand{\EnMeasSlowOneFive}{3.9}
\newcommand{\EnMeasSlowTtFive}{2.4}
\newcommand{\EnMeasSlowTkFive}{2.1}
\newcommand{\EnMeasSlowOneLoFive}{2.7}
\newcommand{\EnMeasSlowOneHiFive}{5.3}
\newcommand{\EnMeasRatioFive}{0.69}
\newcommand{\EnMeasRatioLoFive}{0.44}
\newcommand{\EnMeasRatioHiFive}{0.93}
\newcommand{\EnMeasRhoFive}{0.97}

\newcommand{\EnLifeLrBinFive}{0.23}
\newcommand{\EnLifeXgbBinFive}{0.80}
\newcommand{\EnLifeLgbFineFive}{7.2}
\newcommand{\EnLifeRfFineFive}{3.6}
\newcommand{\EnLifeWakeLoFive}{24}
\newcommand{\EnLifeWakeHiFive}{28}
\newcommand{\EnMeasOverLo}{1.9}
\newcommand{\EnMeasOverHi}{4.4}
\newcommand{\EnInvMaxMeas}{5.0}
\newcommand{\EnMapFamHundFive}{73.4}
\newcommand{\EnMapBinHundFive}{0.1}
\newcommand{\EnMapFamThouFive}{81.4}
\newcommand{\EnMapBinThouFive}{5.4}
\newcommand{\EnMapFamTenkFive}{76.0}
\newcommand{\EnMapBinTenkFive}{16.4}
\newcommand{\EnPropRhoFour}{1.27}
\newcommand{\EnPropErrFour}{13}
\newcommand{\EnPropCertFour}{82}
\newcommand{\EnPropFlipFour}{2}
\newcommand{\EnPropRFour}{0.61}
\newcommand{\EnPropBoundFour}{0.42}
\newcommand{\EnPropBetaFour}{1.05}
\newcommand{\EnPropBetaErrFour}{2.7}
\newcommand{\EnPropPairs}{630}
\newcommand{\EnPropRhoFive}{1.31}
\newcommand{\EnPropErrFive}{15}
\newcommand{\EnPropCertFive}{80}
\newcommand{\EnPropFlipFive}{8}
\newcommand{\EnPropRFive}{0.68}
\newcommand{\EnPropBoundFive}{0.43}
\newcommand{\EnPropBetaFive}{1.02}
\newcommand{\EnPropBetaErrFive}{5.9}
\newcommand{\EnOneBinUFour}{0.0}
\newcommand{\EnOneBinTFour}{0.9}
\newcommand{\EnOneBinUFive}{0.0}
\newcommand{\EnOneBinTFive}{2.3}
\newcommand{\EnOneFamULo}{65.1}
\newcommand{\EnOneFamUHi}{67.7}
\newcommand{\EnOneFamTLo}{58.6}
\newcommand{\EnOneFamTHi}{62.0}

\newcommand{\UtrDetFive}{0.924\,$\pm$\,0.002}
\newcommand{\UtrTypeFive}{0.313\,$\pm$\,0.005}
\newcommand{\UfsDetFive}{0.605\,$\pm$\,0.007}
\newcommand{\UfsTypeFive}{0.036\,$\pm$\,0.023}

\newcommand{\UqwenAUC}{0.440\,$\pm$\,0.006}

\newcommand{\SurvMaxOrig}{37}
\newcommand{\NDMaxOrig}{18}

\newcommand{\TzsAUC}{0.199\,$\pm$\,0.014}

\newcommand{\TtrTypeFive}{0.785\,$\pm$\,0.029}

\newcommand{\TrowsScanned}{27{,}520{,}260}
\newcommand{\TrowsKept}{600{,}154}
\newcommand{\TbenignPct}{61.08}
\newcommand{\NjudgeRuns}{24}
\newcommand{\NrunsNone}{21}

\newcommand{\NrunsNoWin}{23}
\newcommand{\NrunsCert}{2}

\newcommand{\LpWinN}{12}
\newcommand{\LpPrice}{0.28}

\newcommand{\LpRefN}{200{,}000}

\newcommand{\Nflows}{2{,}465}
\newcommand{\NflowsTon}{2{,}267}
\newcommand{\NevalUNSW}{87{,}671}
\newcommand{\NevalTon}{204{,}053}

\usepackage{booktabs}
\usepackage{graphicx}
\usepackage{xcolor}
\graphicspath{{./illustrations/figures/}}

\newcommand{\FPR}{\mathrm{FPR}_{\mathrm{ben}}}
\newcommand{\Rdet}{R_{\mathrm{det}}}
\newcommand{\Rtyp}{R_{\mathrm{type}}}

\DeclareFontFamily{OMS}{LinuxBiolinumT-TLF}{\skewchar\font 48 }
\DeclareFontShape{OMS}{LinuxBiolinumT-TLF}{m}{n}{<-> cmsy10}{}

\setcopyright{none}
\acmJournal{TOSN}
\acmYear{2026}
\acmDOI{}

\begin{document}

\title{Energy-Aware Intrusion Detection Granularity for IoT Gateways}

\author{Huixue Han}
\affiliation{\institution{School of Computer Science, Queensland University of Technology}\city{Brisbane}\country{Australia}}
\email{n12101419@qut.edu.au}

\author{Shangzhi Xu}
\affiliation{\institution{University of New South Wales Canberra}\city{Canberra}\country{Australia}}
\email{z5500277@ad.unsw.edu.au}

\author{Tao Liu}
\affiliation{\institution{School of Computer Science, Queensland University of Technology}\city{Brisbane}\country{Australia}}
\email{t38.liu@qut.edu.au}

\author{Yu-Chu Tian}
\authornote{Corresponding author.}
\affiliation{\institution{School of Computer Science, Queensland University of Technology}\city{Brisbane}\country{Australia}}
\email{y.tian@qut.edu.au}

\author{Chunjie Zhou}
\affiliation{\institution{School of Artificial Intelligence and Automation, Huazhong University of Science and Technology}\city{Wuhan}\country{China}}
\email{cjiezhou@hust.edu.cn}

\begin{abstract}
As IoT deployments grow, network intrusion detection has become critical to edge security, and a gateway detector can output a binary alarm, an attack family, or a fine-grained attack class. Current studies evaluate these alternatives by predictive performance and, less often, latency and footprint. Which granularity a resource-constrained gateway should deploy under simultaneous latency, memory, and energy constraints remains unresolved, and the energy implications are largely unexplored. This paper presents an energy-aware framework for comparing label granularities on IoT gateways. It delivers a deployment-driven regime map of the three granularities under operational costs, memory budgets, serving modes, and energy constraints. A latency-based energy model is derived and validated on Raspberry~Pi~4B and Pi~5 gateways. A weight-free exclusion test combining Pareto dominance with linear-cost certification removes configurations that are optimal under no cost preference. Experiments on UNSW-NB15, NF-ToN-IoT-v3, and NF-BoT-IoT-v3 with six model families show that the optimal granularity is deployment-dependent. The macro-F1 leaderboard model is rarely the least-cost choice, while all three granularities remain Pareto-optimal. Serving mode, memory, and energy constraints alter the selection, and detector energy can be inferred from latency once the gateway's power characteristics are known.
\end{abstract}


\maketitle

\section{Introduction}
\label{sec:intro}

The Internet of Things (IoT) has become a key enabling technology for pervasive sensing, automation, and intelligent services. As IoT deployments continue to expand, network intrusion detection has become an essential security function for safeguarding connected devices and services. In many deployments, intrusion detection is performed at an IoT gateway that monitors traffic flows between constrained devices and external networks. Unlike cloud servers, IoT gateways operate under stringent resource constraints, including limited processing capability, memory capacity, and energy availability. Such constraints are particularly important in battery-powered and energy-harvesting deployments, such as environmental monitoring and underwater sensor networks, where the detector shares the energy store of sensing and communication~\cite{akyildiz2005underwater,anastasi2009energy}.

Recent advances in intrusion detection have significantly expanded the spectrum of models that can be deployed on such gateways. One line of research develops supervised machine-learning detectors trained on network-flow datasets~\cite{han2024zombie,nguyen2022realguard}. Such detectors may produce outputs at multiple levels of detail, ranging from binary attack detection to attack-family identification and fine-grained attack classification, but are typically evaluated at the finest label granularity provided by the dataset. Another line investigates language models and hosted decision models that answer in a single pass, with little or no task-specific training~\cite{houssel2024explainable,zhang2024incontext}. Existing studies usually compare detectors using predictive metrics such as accuracy or macro-F1 score and, less frequently, deployment metrics such as latency or model footprint. Energy consumption, when reported, is evaluated on a fixed hardware platform for the models that study considers~\cite{tekin2023energy}.

In short, these lines of work leave three gaps. First, detectors are evaluated at the finest label granularity a dataset offers and timed as multicore batch throughput rather than as a gateway serves flows, so the granularity a gateway should deploy under its own serving mode, memory, and energy supply is left open. Second, energy is measured per detector on one board, which requires a power meter for every candidate model, and its relation to latency, which is cheap to measure, is not characterized. Third, the costs of a detector are heterogeneous, and no public dataset measures the weights that would trade false alarms, missed attacks, attack-type errors, and latency against one another~\cite{elkan2001cost}, so any single ranking rests on weights chosen by the evaluator.

These gaps leave a fundamental deployment question unanswered: what level of intrusion information should an IoT gateway provide? A binary detector can indicate whether a flow is malicious, whereas family-level and fine-grained detectors provide progressively more detailed attack information. These alternatives differ not only in detection performance but also in latency, memory usage, and energy consumption. Existing benchmark rankings provide limited guidance because they optimize predictive performance under fixed evaluation settings, not deployment objectives. Consequently, the detector that achieves the highest benchmark score may not be the most suitable choice for a resource-constrained gateway.

This paper presents an energy-aware framework for evaluating intrusion detection granularity on IoT gateways. The framework addresses this deployment question, formalized as the granularity selection problem, by jointly considering prediction quality, latency, memory footprint, and energy consumption. Specific contributions include:
\begin{enumerate}
\item A deployment-driven regime map is introduced to identify the intrusion detection granularity that minimizes operational cost under different combinations of serving modes, memory budgets, energy budgets, and deployment preferences. 

\item A latency-based energy model is developed and validated on Raspberry~Pi~4B and Raspberry~Pi~5 gateways, enabling detector energy consumption to be inferred from latency once platform power characteristics are known. 

\item A weight-free exclusion test is proposed by combining Pareto dominance with linear-cost certification, allowing configurations that can never be optimal under any deployment preference to be removed without user-specified cost weights. 

\item Evidence is provided that conventional machine-learning detectors are better than the evaluated language-model and decision-model judges under gateway deployment constraints.
\end{enumerate}

Experimental results show that the optimal granularity is deployment-dependent rather than benchmark-dependent. The macro-F1 leaderboard model is rarely the least-cost choice, while binary, family-level, and fine-grained detectors all remain Pareto-optimal. The proposed energy model accurately estimates detector energy consumption on two Raspberry~Pi platforms, and the weight-free exclusion test consistently excludes the evaluated language-model and decision-model judges.

The remainder of this paper is organized as follows. Section~\ref{sec:related} reviews related work. Section~\ref{sec:problemformulation} formulates the granularity selection problem. The problem solving including our framework and methodology is described in Section~\ref{sec:problemsolving}. This is followed by Section~\ref{sec:regime} on intrusion detection granularity under batch-throughput latency, and Section~\ref{sec:gateway} on deployment-aware granularity selection under gateway latency, memory, and energy constraints. Section~\ref{sec:judge} evaluates the language-model and decision-model judges. Section~\ref{sec:threats} discusses transferability, calibration, scope, and threats to validity. Finally, Section~\ref{sec:conclusion} concludes the paper.

\section{Related Work and Motivations}
\label{sec:related}

This paper addresses a deployment question rather than a model-design question: which intrusion detection granularity should an IoT gateway deploy under latency, memory, and energy constraints? Answering this question requires evidence from several research areas, including IoT intrusion detection, gateway deployment costs, cost-sensitive evaluation, attack classification, language-model-based intrusion detection, calibration, and resource limits on edge platforms. This section reviews these areas and identifies the technical requirements that motivate the proposed framework.

\paragraph{Intrusion detection for IoT networks and edge inference.} 
Network intrusion detection system (NIDS) flow datasets with IoT
telemetry~\cite{alsaedi2020toniot,
booij2022toniot,koroniotis2019botiot,neto2023ciciot,garcia2020iot23} and the
standardized NetFlow feature sets built on
them~\cite{sarhan2022standard,luay2025netflowv3} make studies across datasets
possible; UNSW-NB15 remains a widely used benchmark of enterprise
traffic~\cite{moustafa2015unsw}. Work on IoT intrusion detection in this
journal and elsewhere emphasizes lightweight models and edge or federated
deployment~\cite{han2024zombie}. Such work typically reports model quality at
a fixed label granularity, usually the finest the dataset offers, and reports
latency, if at all, as batch throughput. Our question precedes model choice:
given the gateway's serving mode and memory, which label granularity should
the deployed model have? Tree ensembles remain competitive with, and often
ahead of, deep models on tabular
data~\cite{grinsztajn2022tree,gorishniy2021tabular}; all six families we use
are trees, tree ensembles or linear models.

\paragraph{Detector cost and deployment constraints on gateways.} 
Detectors for IoT gateways are commonly benchmarked on Raspberry~Pi platforms~\cite{mirsky2018kitsune,nguyen2022realguard}. Prior work has reported that detector energy consumption varies across machine-learning models when deployed on resource-constrained IoT hardware~\cite{tekin2023energy}. Other work has examined inference latency under different execution modes, including single-flow and buffered processing, on resource-constrained edge platforms~\cite{hmimou2026hailo}. These studies show that detector latency, memory footprint, and energy consumption differ across models and execution modes. However, energy has been treated primarily as a property of individual detectors rather than as a factor in selecting intrusion detection label granularity; latency and power are reported side by side, but their relation is not modelled. It remains unclear how energy considerations should influence the choice between binary, family-level, and fine-grained intrusion detection on resource-constrained gateways. Motivated by this gap, we measure the power added by intrusion detectors with an external bench supply on two gateway platforms and relate it to label granularity and serving mode.

The memory and latency budgets available to intrusion detection are unlikely to remain static. Emerging gateway workloads, including post-quantum cryptographic protocols, consume substantially more bandwidth than their classical counterparts~\cite{nist2024fips203,kampanakis2024dataheavy}. As gateways assume additional security responsibilities, the resources available to intrusion detection become deployment-dependent, reinforcing the need to evaluate detector granularity under explicit memory and latency constraints.

\paragraph{Cost-sensitive evaluation and dominance.}
The base rate fallacy makes benign false positives the dominant operational
cost of intrusion detection~\cite{axelsson2000baserate}. The gap between
benchmark scores and deployment is documented for closed-world
assumptions~\cite{sommer2010outside} and, more broadly, for machine learning
in security~\cite{arp2022dos,apruzzese2023sok}. Cost-sensitive evaluation
makes the weights explicit~\cite{elkan2001cost}; cost curves plot expected
cost against operating conditions~\cite{drummond2006costcurves}. In two
dimensions our dominance test is the ROC convex hull argument: a classifier
inside the hull is optimal for no class prior and no
cost~\cite{provost2001robust}. Multiclass generalizations treat the classes
as dimensions of an ROC
surface~\cite{everson2006multiclass,landgrebe2008efficient}, average
pairwise AUCs~\cite{handtill2001simple}, or reoptimize a trained classifier
for new costs~\cite{bourke2008reoptimizing}. It is standard in multiobjective
optimization that no dominated point minimizes any monotone
scalarization~\cite{emmerich2018tutorial}, and multiobjective hyperparameter
search trades accuracy against latency on a Pareto
front~\cite{karl2023multiobjective}. We extend the test in two ways: its axes
are heterogeneous deployment costs, including model size, and it excludes a
whole model class against a pool of hundreds of trained configurations.

\paragraph{Detection versus attack-type classification.}
Splitting the cost of a missed minority attack into a miss and a triage gap
corresponds to a two-level hierarchical classification
loss~\cite{silla2011survey}. Two-stage detectors realize the hierarchy as a
binary gate followed by a multiclass
head~\cite{khan2019tsdl,verkerken2023hierarchical}, and alert triage systems
price analyst effort per alert~\cite{hassan2019nodoze}. The cascades in our
pool are such detectors, and the decomposition is what lets a binary screener
be credited for the attacks it detects.

\paragraph{Language and decision models as detectors.} 
Serializing a table row as text lets a language model classify it with few or
no examples~\cite{hegselmann2023tabllm}; prior-fitted transformers classify
small tables in one forward pass~\cite{hollmann2023tabpfn}. For intrusion
detection the evidence is mixed: GPT-4 and Llama~3 queried zero-shot on
NetFlow records struggle to detect attacks
precisely~\cite{houssel2024explainable}; GPT-4 with ten in-context examples
exceeds 95\% accuracy on another dataset~\cite{zhang2024incontext}. We
evaluate two such models, referred to as judges, which are System-1 in the
sense of the reasoning literature~\cite{li2025system1to2}: they answer in one
pass without generated reasoning. One is a hosted decision model documented
by its vendor~\cite{typesafe2026jev}. The other is an open general-purpose
instruction-tuned language model~\cite{qwen25instruct} whose answer is read
from its next-token distribution. Our evaluation differs from prior work
in three respects: no gradient updates, four deployment costs at matched
false positive budgets in place of aggregate accuracy, and a reference pool
of 990 configurations in place of a few baselines.

\paragraph{Calibration.}
Isotonic regression per class is the standard nonparametric multiclass
recalibration~\cite{zadrozny2002multiclass}; expected calibration error (ECE)
is its usual summary~\cite{guo2017calibration}. Because our thresholds are
swept on class probabilities, a monotone recalibration can change which
configurations exist, and we test whether it changes the map.

\paragraph{Technical motivations.} The reviewed literature motivates three requirements for deployment-aware granularity selection on IoT gateways: 1) A deployment-driven framework for evaluating intrusion detection label granularity under gateway serving modes, memory budgets, and energy constraints; 2) An energy model that enables detector energy consumption to be inferred from latency measurements; and 3) A method for excluding configurations without requiring user-specified cost weights.

\section{Problem Formulation}
\label{sec:problemformulation}

This section formalizes the granularity selection problem. A detector configuration on an IoT gateway is represented by a vector of deployment costs and characterized by a set of deployment parameters. The resulting formulation is a constrained optimization problem whose solution determines the detector configuration, and hence the intrusion detection granularity, to be deployed on the gateway. For completeness, we also introduce the formal definitions of the regime map, latency-based energy model, and weight-free exclusion test used in later sections.

\subsection{Configurations and Costs}
\label{sec:costs}

A detector configuration $c$ consists of a trained model, a label granularity $g$, and a decision rule. The label granularity may be binary, family-level, fine-grained, or cascade (family-level detectors are labeled 4-family in the figures and tables). The decision rule is either the argmax output of the model or a threshold $\tau$ applied to the attack probability (binary) or to the largest attack-class probability (family-level and fine-grained), below which a flow is classified as benign. A cascade combines a binary gate at threshold $\tau_g$ with a fine-grained classifier that is applied only to the flows passed by the gate.

A configuration is evaluated through a set of prediction and deployment costs rather than a single aggregate metric. Scored on held-out flows, each configuration $c$ is characterized by three rates: \begin{itemize} 
\item A benign false positive rate $\FPR(c)$; 
\item A minority attack detection recall $\Rdet(c)$, defined as the fraction of minority-attack flows that are identified as attacks regardless of attack type; and
\item A typing recall $\Rtyp(c)\le\Rdet(c)$, defined as the fraction of minority-attack flows that are both detected and assigned the correct attack type (or attack family for family-level detectors). 
\end{itemize}

The usual minority attack error therefore decomposes as 
\begin{equation} 
1-\Rtyp = \underbrace{(1-\Rdet)}_{\text{miss}} + \underbrace{(\Rdet-\Rtyp)}_{\text{triage gap}}. 
\label{eq:decomp} 
\end{equation}
The miss term measures attacks that are not detected, whereas the triage gap measures attacks that are detected but assigned the wrong type. A binary detector has $\Rtyp=0$ by construction, so its triage gap equals its detection recall and its miss remains $1-\Rdet$, as required by Equation~\eqref{eq:decomp}.

Let $\ell(c)$ denote the latency per flow of configuration $c$. Each configuration is represented by the deployment-cost vector 
\begin{equation} 
v(c) = \left[ \FPR(c),\; 1-\Rdet(c),\; \Rdet(c)-\Rtyp(c),\; \ell(c) \right]^T. 
\end{equation} 
The four axes correspond, respectively, to false alarms, missed attacks, attack-typing errors, and latency per flow. Lower values are preferred on all axes. These costs are retained as separate dimensions because their relative importance depends on the deployment environment and operational objectives. A single metric such as accuracy or macro-F1 cannot represent all possible deployment preferences.

Energy does not appear as an additional axis. For a given gateway platform, detector energy can be inferred from latency together with platform power characteristics, as will be shown later. It is therefore incorporated through deployment constraints rather than as a separate cost dimension.

\subsection{Deployment parameters}
\label{sec:params}

The costs defined above characterize detector behaviour, whereas deployment parameters characterize the operating conditions of the gateway on which the detector is deployed. These parameters determine whether a detector configuration is feasible under a given deployment scenario. 

We distinguish between detector latency measured in isolation and detector latency experienced in deployment. Let $\ell(c,b)$ denote the latency per flow of configuration $c$ when served in batches of size $b$ (i.e., the number of flows per inference call). Here, $b=1$ corresponds to single-flow execution, whereas larger values of $b$ correspond to buffered execution. Typical benchmark measurements are obtained at approximately $b\approx2\times10^4$. 

Let $m(c)$ denote the memory footprint of configuration $c$, and let $P_{\mathrm{add}}(c,b)$ denote the additional power consumed by the detector under batch size $b$. A deployment is further characterized by a flow arrival rate $\lambda$, a memory budget $M$, and a power budget $\bar P$.

\subsection{Objective and Constraints} 
\label{subsec:objective}

Given the deployment costs and parameters defined above, a gateway deployment evaluates a detector configuration through a weighted deployment cost. Let 
\begin{equation} 
w_f\ge0, w_m\ge0, w_t\ge0, w_\ell \ge0, \quad w_f+w_m+wt+w_\ell=1
\label{eqn:wi}
\end{equation} 
be non-negative weights to represent the relative importance assigned to false alarms, missed attacks, attack-typing errors, and latency, respectively. They form a vector 
\begin{equation}
w=[w_f, w_m, w_t, w_\ell]^T.  
\label{eqn:w}
\end{equation} 
Different deployments may assign different weights according to their operational requirements, security priorities, and resource constraints. 

Our objective is to minimize the deployment cost $J(c)$ of configuration $c$
\begin{equation} 
J(c)=\min~w^{\mathsf T} \tilde v(c).  
\label{eqn:objective} 
\end{equation} 
where $\tilde v(c) \in [0,1]^4$ is the cost vector $v(c)$ with each axis being min-max normalized over the the unconstrained pool $P$ and its latency being measured at the batch size at which $c$ is served. 

A configuration is feasible only if it satisfies the resource limits imposed by the gateway. Feasibility therefore requires to meet the following memory constraint: 
\begin{align} 
s(c)\le M, 
\label{eq:memconstraint}
\end{align} 
where $s(c)$ is the serialized size $c$. 

Feasibility also requires to meet the following power constraint:
\begin{equation} 
 P_{\mathrm{add}}(c,\lambda)\le \bar P.  
\label{eq:powerconstraint} 
\end{equation}

The detector must also process arriving flows fast enough to avoid unbounded queue growth. For flows that arrive at an average rate $\lambda$, let $b_c$ denote the largest batch that c can form with a deadline $D$, the call time $T_c(b)$ must satisfy:
\begin{equation} 
T_c(b_c) \leq b_c/\lambda. 
\label{eqn:Tc} 
\end{equation}

The above constraints characterize the feasible deployment region. Within this region, different detector configurations trade off false alarms, missed attacks, attack-typing errors, and latency according to the deployment cost function in Equation~\eqref{eqn:objective}. 

\subsection{Granularity Selection Problem} 
\label{subsec:problem}

Given a deployment cost function in Equation \eqref{eqn:objective} and a set of gateway resource constraints \eqref{eq:memconstraint} through \eqref{eqn:Tc}, the granularity selection problem is now formaly formulated as a constrained optimization problem that minimized the deployment cost function subject to the constraints, i.e.,
\begin{equation}
\begin{cases}
\begin{tabular}{@{}r@{~}c@{~}l@{}} 
    $J(c)$ &= &$\displaystyle\operatorname*{arg min}_{c \in P}~ w^{\top} \tilde v(c)$\\
\multicolumn{2}{c}{s.t.}& $s(c)\le M,$\\
& &$T_c(b_c)\le b_c/\lambda,$\\
& &$P_{\mathrm{add}}(c;\lambda)\le \bar P.$ 
\end{tabular}
\end{cases} 
\label{eq:problem}
\end{equation}

\section{Problem Solving and Methodology}
\label{sec:problemsolving}

Conceptually, the granularity selection problem \eqref{eq:problem} can be solved exactly by enumeration once the deployment preferences and gateway parameters are known because the configuration pool is finite. The practical difficulties are that deployment preferences are generally unknown and that estimating deployment energy for every candidate configuration is expensive. This section presents the methodology used to address these issues and to evaluate intrusion detection granularity on IoT gateways.

\subsection{Cost Scenarios and the Regime Map}
\label{sec:scenarios}
The regime map treats the unknown weights of~\eqref{eqn:objective} as random. We fix
the triage weight $\delta$, the price the operator puts on attack type
information, and draw $(\alpha,\beta,\gamma)$ from a Dirichlet prior scaled to
$1-\delta$; each draw is a cost scenario. The reference setting is
$\delta=0.2$, a uniform prior, min--max normalization of each axis over the
pool, and $\log_{10}$ latency; alternatives to each of these choices are run as
variants (Section~\ref{sec:regime}). For each of 200{,}000 scenarios the
solution $c^{*}(w)$ of~\eqref{eq:problem} is recorded. The \emph{regime map} is
the resulting distribution over configurations, summarized as the share of
scenarios won by each granularity $g\bigl(c^{*}(w)\bigr)$ and by the single
configuration that tops the macro-F1 leaderboard (XGBoost, fine-grained,
argmax, in both domains). Shares have a Monte Carlo standard error below 0.11
percentage points.

\subsection{Latency-Based Energy Model}
\label{sec:energymodel}
On a gateway board, configuration $i$ keeps one core busy for its latency per
flow $\ell_i$ on the board and adds the power $\Delta P_i$ of that core above
idle, so its energy per flow is $E_i=\Delta P_i\,\ell_i$. Latency is cheap to
measure on any board, whereas $\Delta P_i$ requires a power meter. If
$\Delta P_i$ were the same for every configuration, energy would be latency
times a constant; on a real board it varies across configurations, but within
an interval. The following proposition turns the width of this interval into
an estimate of energy from latency and a guarantee on the comparisons that
latency alone supports.

\begin{proposition}[Latency-based energy model]
\label{prop:energy}
Let $P_{\mathrm{lo}}\le\Delta P_i\le P_{\mathrm{hi}}$ for every configuration
and $\kappa=P_{\mathrm{hi}}/P_{\mathrm{lo}}$. Then
(i)~$\hat E_i=\sqrt{P_{\mathrm{lo}}P_{\mathrm{hi}}}\,\ell_i$ is within a factor
$\sqrt{\kappa}$ of $E_i$;
(ii)~$\ell_a>\kappa\,\ell_b$ implies $E_a>E_b$; and
(iii)~after the min--max normalization of~\eqref{eqn:objective} with
$\log_{10}$ latency, and provided $R>\log_{10}\kappa$ for the range $R$ of
$\log_{10}\ell$ over the pool, a configuration's energy coordinate differs from
its latency coordinate by at most $\epsilon=2\log_{10}\kappa/(R-\log_{10}\kappa)$,
so a scenario with latency weight $\gamma$ can change its cheapest
configuration only if that configuration leads the next one by at most
$2\gamma\epsilon$.
\end{proposition}

\begin{proof}
(i)~$E_i/\hat E_i=\Delta P_i/\sqrt{P_{\mathrm{lo}}P_{\mathrm{hi}}}\in[\kappa^{-1/2},\kappa^{1/2}]$.
(ii)~$E_a/E_b=(\Delta P_a/\Delta P_b)(\ell_a/\ell_b)>\kappa^{-1}\kappa=1$.
(iii)~With $x_i=\log_{10}\ell_i-\min_k\log_{10}\ell_k\in[0,R]$ and
$y_i=\log_{10}\Delta P_i-\log_{10}P_{\mathrm{lo}}\in[0,w]$, $w=\log_{10}\kappa$,
the energy axis has offset $m=\min_k(x_k+y_k)\in[0,w]$ and range
$R_E\in[R-w,R+w]$, so
$\bigl|(x_i+y_i-m)/R_E-x_i/R\bigr|=\bigl|x_i(R-R_E)+R(y_i-m)\bigr|/(RR_E)\le2w/(R-w)$.
A change of at most $\gamma\epsilon$ in each of two configurations' costs
changes their difference by at most $2\gamma\epsilon$.
\end{proof}


\subsection{Exclusion Without Weights}
\label{sec:dominance}
Configuration $c'$ \emph{dominates} $c$ if $v(c')\le v(c)$ componentwise with
at least one strict inequality. If $c'$ dominates $c$ then every cost $L=h(v)$
with $h$ strictly increasing in each argument satisfies $L(c')<L(c)$, and the
same holds after any strictly increasing transform of any axis. The proof is
one line; restricted to two axes and linear $h$ it is the dominance half of
the ROC convex hull argument~\cite{provost2001robust}. Its practical content
is the second clause. A weighted cost must put a false positive rate and a
latency on a common scale, and that choice can reverse the regime map
(Section~\ref{sec:regime}); a dominance verdict cannot be reversed by it.
Dominance is sufficient, not necessary, for never being optimal, so we use it
only to \emph{exclude} candidates, never to rank survivors.

For linear costs the test can be made exact. Let $\Delta$ be the simplex of
nonnegative weight vectors on the four axes and let
\begin{equation}
t^{*}(c) \;=\; \max_{w\in\Delta}\;\min_{c'\in P}\; w^{\top}\bigl(v(c')-v(c)\bigr)
\label{eq:lp}
\end{equation}
over a pool $P$, a linear program. Configuration $c$ is strictly cheaper than
every member of $P$ under some linear cost if and only if $t^{*}(c)>0$. If
$t^{*}(c)\le0$, the minimax theorem gives a convex combination of pool
configurations that is componentwise no worse than $v(c)$, a certificate
that no linear cost selects $c$; configurations that pass the dominance test
but fail this one are the unsupported efficient points of multicriteria
optimization~\cite{geoffrion1968proper}. Because $w$ ranges over the whole
simplex, the verdict is the same under every positive affine rescaling of every axis,
and so for every choice of units and every min--max scale. It covers linear
costs, where dominance covers every increasing one; we apply it after the
dominance test. Together, the dominance test and the linear program form the
\emph{weight-free exclusion test}.

A dominance verdict is only as strong as the coverage of the pool it is
computed against. If the pool's threshold grid stops short of an axis, a
candidate that lies beyond the grid's end survives only because the pool has
no configuration there. We therefore require the threshold grid to reach the
trained models' floor on every axis, and
Section~\ref{sec:coverage} shows the effect of a grid that does not
reach it.

\subsection{Energy-Aware Granularity Framework}
\label{sec:framework}

\begin{figure}[t]
\centering
\includegraphics[width=\linewidth]{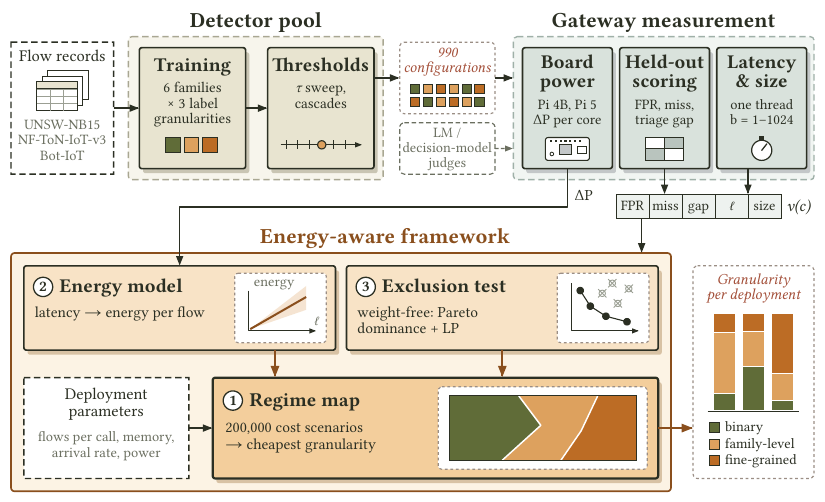}
\Description{Block diagram in two bands. The top band runs left to right: flow records from three datasets (UNSW-NB15, NF-ToN-IoT-v3, Bot-IoT) enter the detector pool, where training of six model families at three label granularities is followed by threshold sweeps and cascades, giving 990 configurations; these enter the gateway measurement, which has three blocks: board power on a Raspberry Pi 4B and Pi 5, held-out scoring, and latency and size on one thread. A dashed box shows language-model and decision-model judges entering the same measurement. Held-out scoring and latency and size produce the cost vector (false positive rate, miss, triage gap, latency, size), which feeds the energy-aware framework in the bottom band, and board power feeds the added power to the energy model. In the framework, the energy model (2), drawn with a schematic line of energy against latency, and the exclusion test (3), drawn with a schematic Pareto front and crossed-out points, both feed the regime map (1), which also receives the deployment parameters (flows per call, memory, arrival rate, power). The regime map outputs stacked bars of the share of binary, family-level and fine-grained granularity per deployment.}
\caption{Architecture of the energy-aware framework. Trained configurations are scored on held-out flows and measured as a gateway serves them, giving each configuration a cost vector $v(c)$. The regime map \textcircled{1} gives the share of cost scenarios won by each granularity under the deployment parameters. It draws on the latency-based energy model \textcircled{2}. The energy model converts latency into energy per flow, and on the weight-free exclusion test \textcircled{3}, which removes configurations that no cost can select. Language-model and decision-model judges pass through the same scoring and are excluded (Section~\ref{sec:judge}).}
\label{fig:framework}
\end{figure}

The architecture of the proposed energy-aware granularity framework for IoT gateways is depicted in Figure~\ref{fig:framework}. Flow records from three datasets train a detector pool of six model families at three label granularities, and thresholds and cascades turn the trained models into 990 configurations per run. Every configuration is scored on held-out flows and measured as a gateway serves it, which gives its cost vector $v(c)$, and two Raspberry~Pi boards supply power measurements. 

\paragraph{Regime map.} The regime map samples 200{,}000 cost scenarios and records the cheapest configuration. It is computed first under batch throughput and then under the deployment parameters of a gateway: flows per call, memory budgets, arrival rates, and power budgets.

\paragraph{Latency-based energy model.} On each board, the power that one busy core adds is measured for every trained model with a bench supply (Section~\ref{sec:gwsetup}). Its spread across models is bounded by $\kappa=P_{\mathrm{hi}}/P_{\mathrm{lo}}$, and Proposition~\ref{prop:energy} turns this bound into an estimate of energy per flow from latency per flow, a certificate of the energy order of model pairs, and a bound on how far the regime map moves when energy replaces latency. A new board then needs its idle power and the added power of a few configurations; its latency measurements carry the energy comparison.

\paragraph{Weight-free exclusion test.} Pareto dominance over the cost vectors and the linear program of Equation~\eqref{eq:lp} identify the configurations that are cheapest under no increasing cost and under no linear cost, respectively. The test needs no cost weights and no choice of units, and it is applied both to the trained pool and to the judges.

\subsection{Domains}
\textbf{UNSW-NB15}~\cite{moustafa2015unsw} is used in its publisher split
(175{,}341 training and 82{,}332 test flows, 42 features, nine attack classes
plus normal). The minority classes are Analysis, Backdoor, Shellcode and
Worms. The family granularity groups the attack classes into Probe (Analysis,
Reconnaissance, Fuzzers), DoS/Exploit (DoS, Exploits, Generic) and Malware/C2
(Backdoor, Shellcode, Worms).

\textbf{NF-ToN-IoT-v3}~\cite{sarhan2022standard,
luay2025netflowv3,alsaedi2020toniot} is the main IoT domain. The full release of
\TrowsScanned{} flows is streamed once and subsampled by Bernoulli sampling to
\TrowsKept{} flows, which preserves its \TbenignPct\% benign base rate. The
two flow timestamp columns are dropped because they leak the attack schedule
within a domain. The minority classes are the four rarest in the full stream
(ransomware, mitm, backdoor, dos); the family granularity groups the attack
classes into Recon (scanning, xss), Flood (dos, ddos), Exploit (injection,
password, mitm) and Malware (backdoor, ransomware).

A third domain,
\textbf{NF-BoT-IoT-v3}~\cite{sarhan2022standard,koroniotis2019botiot}, is used
only for the transfer and gateway analyses. Its \BotRows{} flows are streamed
and subsampled by Bernoulli sampling to \BotKept, of which \BotBenignPct\% are benign and
\BotTheft{} belong to the rarest class (Theft). Its false positive axis is
therefore resolved on about six hundred EVAL flows, and we treat it as a
coarse replicate. It has four attack classes; the minority set is the two
rarest (Theft, Reconnaissance), and the families are Recon (Reconnaissance),
Flood (DoS, DDoS) and Exploit (Theft). Each domain is trained natively; no
model crosses domains.

\subsection{The Configuration Pool}
Six tabular families (logistic regression, decision tree, random forest,
XGBoost, LightGBM and CatBoost~\cite{breiman2001random,chen2016xgboost,
ke2017lightgbm,prokhorenkova2018catboost,pedregosa2011scikit}) are trained at
three granularities with fixed hyperparameters. Each thresholded model
contributes its argmax and thresholds
$\tau\in\{0.001,0.002,0.005,0.01\}$ and $\tau\in\{0.02,0.04,\dots,0.98\}$;
each family
contributes three cascades with gates $\tau_g\in\{0.3,0.5,0.7\}$. That is
\NPool{} configurations per training run. The held-out split is divided,
stratified by class, into a SELECT half and an EVAL half. Thresholds,
normalizers and the regime map are built on SELECT, and all costs are paid on
EVAL (\NevalUNSW{} flows on UNSW-NB15, \NevalTon{} on NF-ToN-IoT-v3). UNSW-NB15
is run over five model seeds on the publisher split and three stratified
resplits of the pooled data; NF-ToN-IoT-v3 over three seeds. The four lowest thresholds extend the grid
to the trained models' floor on the miss axis (Section~\ref{sec:coverage}).

\subsection{Gateway Measurement}
\label{sec:gwsetup}
For one training seed per domain, every model and the preprocessing
transformer are serialized and probed in a fresh process with all BLAS and OpenMP
thread pools pinned to one thread and the library's own thread count set to
one. In that process we record serialized size, peak resident set size before
and after loading, and latency per flow at $b=1$ (median and tail of 1{,}000 calls with one flow each, after warmup), $b=32$ (50 calls) and $b=1024$ (5 calls) on
2{,}048 held-out flows. Each model is also exported to ONNX and served by ONNX
Runtime~\cite{onnxruntime} with both of its thread pools limited to one thread. Exports
agree with the originals on at least \OnnxAgreeMin{} of argmax decisions, and
probabilities agree to $\OnnxDpRest$ except for the UNSW-NB15 LightGBM
family and fine models ($\OnnxDpLgbFam$ and \OnnxDpLgbMc). A cascade's latency
is the gate's plus its pass rate times the typer's; its size is the sum. Timing
noise is measured by three further repeats of the probe, and the probe is also
run on the models of two further seeds per domain; the main text reports means
over seeds with each seed's own footprint where measured.

\paragraph{Computing environment and gateway boards.}
The laptop measurements run on one core of an Apple M5 Pro laptop with ONNX
Runtime 1.30.0. The two gateway boards are a Raspberry~Pi~4B
(4$\times$Cortex-A72, 8\,GB) and a Raspberry~Pi~5 (4$\times$Cortex-A76,
8\,GB), both with Python 3.13.5 and ONNX Runtime 1.31.1. A bench power supply
(Rohde \& Schwarz NGE103B) feeds each board at 5.00\,V and logs its power
every 0.1\,s. Each board serves each of the \EnMeasNmod{} trained
configurations of both domains under ONNX Runtime on one thread for 20\,s
after an 8\,s idle reference, in shuffled order, \EnMeasReps{} times;
four-core bursts at the start and end of the session align the supply's clock
with the board's. The added power of a configuration is the median power while
it runs less the median of its idle reference, and its latency at 1, 32 and
1{,}024 flows per call is measured on the board with the protocol above.
Section~\ref{sec:scope} discusses what the laptop measurements do and do
not license.

\subsection{Judges}
\label{sec:judges}
Two judges are evaluated: Jev, a hosted System-1 decision model (TypeSafe, version 1.13.0)~\cite{typesafe2026jev}, and Qwen2.5-1.5B-Instruct~\cite{qwen25instruct} (revision \texttt{989aa79}), an open-weights language model that answers without generation, its detection score being $P(\text{yes})/(P(\text{yes})+P(\text{no}))$ over its next token. Qwen2.5-1.5B is scored on a GPU in bfloat16, and its latency and memory are measured on CPU. Each flow's raw features are serialized as \texttt{key=value} lines, and each request asks a Boolean detection question and a $k$-way choice over the dataset authors' class definitions; thresholds on the two probabilities give 99 configurations per judge run. Few-shot arms prepend $k\in\{1,3,5\}$ labeled flows per class from the SELECT half. Each arm is run on three independent samples of 200 flows per attack class and 800 benign flows from EVAL (\Nflows{} on UNSW-NB15, \NflowsTon{} on NF-ToN-IoT-v3; rare classes are taken whole), weighted so that every rate is a Horvitz--Thompson estimate at the natural base rate. Request sizes are recorded for the hosted judge, and parameter count, resident memory, and latency on one thread for the local one.

\subsection{Evaluation Metrics}
\label{sec:metrics}
The same metrics are computed for every configuration, trained or judge, in
every domain. Each configuration is scored on four costs, lower being better on each: the benign false
positive rate $\FPR$, the minority miss $1-\Rdet$, the triage gap
$\Rdet-\Rtyp$, and the latency per flow $\ell$; serialized size is a fifth
axis where memory matters. A regime map reports the share of cost scenarios in
which each granularity, or the macro-F1 leaderboard model, is cheapest; a share
records how often a choice is cheapest and is not better for being higher.
Deployment regret is the extra EVAL cost of the configuration that a map built
on SELECT picks, relative to the cheapest configuration on EVAL, lower being
better.

Judges are also compared at matched benign false positive budgets by
their best minority detection and typing recall, higher being better, and by
weighted detection AUC, where 0.5 is chance. Energy is reported as energy per
flow (mJ), the power a detector adds to the idle board at a given arrival rate
(mW), and the share of battery life it takes,
$P_\text{add}/(P_\text{idle}+P_\text{add})$, all lower being better; the
latency-based energy model is judged by its worst-case estimation error and by
the share of model pairs whose energy order latency certifies. Calibration is
measured by expected calibration error, lower being better.

\section{The Regime Map Under Batch Throughput}
\label{sec:regime}

This section solves the granularity selection problem~\eqref{eq:problem} without constraints, with latency measured as the batch throughput a benchmark reports. It shows how pricing the miss of binary detectors changes the map, quantifies the uncertainty of the map and its deployment regret, and states the coverage that a threshold grid needs.

\subsection{Pricing the Miss of Binary Detectors}
\label{sec:binmiss}
A cost model that scores binary detectors at their argmax with a fixed minority
miss of one, sweeps thresholds only for fine-grained models, and omits the
family granularity and the cascades gives fine-grained models \PaperMC\% of scenarios and the
leaderboard model alone \PaperLB\%. The measured minority miss of the binary
detectors on EVAL is \BinMiss{} (\BinMissLo{} to \BinMissHi{} across families),
\emph{lower} than the fine-grained argmax's \McMiss, because a model that
needs only to put a flow on the attack side of one boundary detects rare
attacks more often than one that must also place it in the right class. 

This
ordering holds in all six families in both domains (Section~\ref{sec:transfer}).
With measured miss and the triage gap priced separately, the binary share at
$\delta=0$, where attack type information is worth nothing, is \DzBin\%. For the reference seed~42 it is \DtBin\% at the reference $\delta=0.2$, with
\DtFam\% family-level, \DtMC\% fine-grained, \DtCas\% cascade, and the
leaderboard model \DtLB\% (Table~\ref{tab:delta}). The fine-grained share
exceeds half only at $\delta\approx\UnswDeltaHalf$, a scenario in which the
operator prices the attack type information at more than half the total cost.

\begin{table}[t]
\caption{UNSW-NB15, training seed 42, uniform prior over the remaining three
weights, 200{,}000 scenarios per row: share of scenarios (\%) won by each
granularity and by the macro-F1 leaderboard model (XGBoost, fine-grained,
argmax), as a function of the triage weight $\delta$. Latency is the pool's
batch throughput measurement.}
\label{tab:delta}
\begin{tabular}{cccccc}
\toprule
$\delta$ & binary & 4-family & fine-grained & cascade & leaderboard best \\
\midrule
0.00 & 99.3 & 0.7 & 0.0 & 0.0 & 0.00 \\
0.05 & 77.5 & 14.9 & 2.8 & 4.8 & 0.50 \\
0.10 & 71.2 & 17.9 & 5.3 & 5.6 & 0.62 \\
0.20 & 57.3 & 27.8 & 9.0 & 5.9 & 0.57 \\
0.30 & 44.7 & 37.7 & 11.6 & 6.0 & 0.14 \\
0.50 & 28.7 & 39.0 & 31.6 & 0.7 & 0.00 \\
0.70 & 0.0 & 11.4 & 88.6 & 0.0 & 0.00 \\
\bottomrule
\end{tabular}

\end{table}

\begin{figure}[t]
\centering
\includegraphics[width=\linewidth]{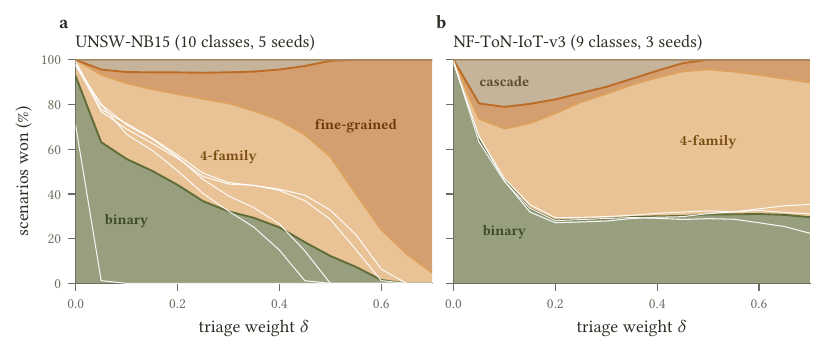}
\Description{Two stacked area charts of the share of scenarios won by binary, family-level, fine-grained and cascade detectors as the triage weight increases from 0 to 0.7, for UNSW-NB15 and NF-ToN-IoT-v3. On UNSW-NB15 the binary share falls from above 90 percent to near zero and the fine-grained share grows as the triage weight rises; on NF-ToN-IoT-v3 the binary share falls to about 30 percent and family-level detectors take most of the rest. Thin white lines show individual training seeds.}
\caption{Share of cost scenarios won by each label granularity as the triage
weight $\delta$ rises, under batch throughput latency. Filled areas are means
over training seeds; white lines are each seed's binary share. The UNSW-NB15
seeds disagree by tens of percentage points on the boundary between binary and family-level detectors; the NF-ToN-IoT-v3 seeds agree.}
\label{fig:delta}
\end{figure}

\subsection{Uncertainty and Sensitivity}
\label{sec:uncert}
The map is a sample statistic of a trained pool and varies with the seed. Over five
training seeds on the publisher split the binary share at $\delta=0.2$ is
\GwUPoolBin\% and the family-level share \GwUPoolFam\% (Figure~\ref{fig:delta}): one
seed's decision tree is good enough at the family granularity to take the
scenarios the others give to logistic regression screeners. Over all eight
runs (five seeds and three resplits) the fine-grained share is \RunsMC\%.
Across \NVariants{} cost model variants (four normalizations, three latency
transforms, three threshold spacings, four pool compositions, three grid
resolutions and three Monte Carlo sizes; Appendix~\ref{app:variants}) the
fine-grained share ranges from \VarMCmin\% to \VarMCmax\% with median
\VarMCmed\%. The binary share moves from \VarBinLog\% to \VarBinLinear\%
when latency is left linear instead of logged; this normalization fragility
motivates Section~\ref{sec:dominance}. Under a prior heavy on $\alpha$,
Dir(8,2,1), the fine-grained share is \AhMC\% and the leaderboard model's
\AhLB\%; under a prior heavy on latency the binary share is \LhBin\%.

Two quantities stay stable across these variations. The leaderboard model is cheapest in at most
\VarLBmax\% of scenarios in any variant and in \RunsLB\% averaged over runs.
Both binary and fine-grained configurations also stay on the front: of
\NPool{} configurations, \NPareto{} are Pareto optimal in the four cost axes,
\ParetoBinary{} binary, \ParetoFamily{} family-level, \ParetoMulticlass{}
fine-grained and \ParetoCascade{} cascades.

\subsection{Deployment Regret}
\label{sec:regret}
A map built on SELECT and used to pick a configuration for each scenario on
EVAL has mean regret of \RegretPctLo\% to \RegretPctHi\% of the oracle cost across
seeds and picks the oracle's granularity in \GranMatch\% of scenarios. It
beats deploying the leaderboard model in \BeatLBlo\% to \BeatLBhi\% of scenarios,
and the leaderboard model's regret is \LBworseLo{} to \LBworseHi{} times larger.
On a $0.02$ grid of weight vectors at $\delta=0.2$, \BoundaryCells{} of
1{,}326 cells lie on a regime boundary. At \TauJumpCells{} of them the
boundary is a threshold change within one model, and only
\TauJumpModelSwitch{} of \TauJumpTotal{} transitions are a change of model. Most of the map's structure therefore comes from threshold choice rather than model choice.

\subsection{The Coverage Requirement}
\label{sec:coverage}
A threshold grid that stops at $\tau=0.02$ lies above the trained models'
floor of $0.012$ to $0.019$ on the minority miss. Extending the grid to
$\tau=0.001$ with the same seeds changes the leaderboard model's share at
$\delta=0.2$ from \CovLBorig\% to \CovLBext\%, its mean over the eight runs from
\CovRunsLBorig\% to \RunsLB\%, its worst case over the \NVariants{} variants
from \CovVarLBorig\% to \CovVarLBext\%, and the front from \CovParetoOrig{} of
918 to \CovParetoExt{} of \NPool{} configurations. The argmax of the leaderboard model sits near the low end of the miss axis, and a grid that does not reach that end leaves it unchallenged there. The same gap lets judge configurations survive: against a grid that stops at $\tau=0.02$, up to \SurvMaxOrig{} judge configurations per run are undominated on UNSW-NB15, \NDMaxOrig{} of them nondegenerate, and the extended grid removes them (Section~\ref{sec:judge}). In general, a threshold grid used for cost scenario or dominance
analysis must extend to the ends of every axis the trained models can reach.

\section{The Regime Map on a Gateway}\label{sec:gateway}

This section solves the granularity selection problem~\eqref{eq:problem} as a gateway serves flows. It replaces batch throughput with latency at one, 32, and 1{,}024 flows per call, and then activates the constraints in~\eqref{eq:problem} in turn: the memory budget~\eqref{eq:memconstraint}, the arrival rate and deadline~\eqref{eqn:Tc}, and the power budget~\eqref{eq:powerconstraint} measured on two Raspberry~Pi boards.

\begin{table}[t]
\caption{Gateway footprint of the trained models, training seed 42, one
thread: serialized size, latency per flow of the Python inference stack at one
and 1{,}024 flows per call, and ONNX Runtime latency at one flow per call. The
preprocessing transformer is probed the same way.}
\label{tab:footprint}
\small\setlength{\tabcolsep}{3.5pt}
\begin{tabular}{llcccccccc}
\toprule
 & & \multicolumn{4}{c}{UNSW-NB15} & \multicolumn{4}{c}{NF-ToN-IoT-v3} \\
\cmidrule(lr){3-6}\cmidrule(lr){7-10}
 & & size & $b{=}1$ & $b{=}1024$ & ORT $b{=}1$ & size & $b{=}1$ & $b{=}1024$ & ORT $b{=}1$ \\
Family & labels & MB & ms & ms & ms & MB & ms & ms & ms \\
\midrule
Logistic regression & binary & 0.001 & 0.037 & 0.0001 & 0.0044 & 0.001 & 0.037 & 0.0001 & 0.0043 \\
Logistic regression & 4-family & 0.002 & 0.039 & 0.0001 & 0.0048 & 0.003 & 0.040 & 0.0001 & 0.0049 \\
Logistic regression & fine-grained & 0.004 & 0.040 & 0.0002 & 0.0047 & 0.005 & 0.039 & 0.0001 & 0.0047 \\
Decision tree & binary & 0.31 & 0.032 & 0.0001 & 0.0031 & 2.02 & 0.032 & 0.0001 & 0.0032 \\
Decision tree & 4-family & 0.64 & 0.032 & 0.0001 & 0.0032 & 2.84 & 0.032 & 0.0001 & 0.0033 \\
Decision tree & fine-grained & 1.29 & 0.032 & 0.0001 & 0.0032 & 3.98 & 0.032 & 0.0001 & 0.0033 \\
CatBoost & binary & 0.19 & 0.061 & 0.0005 & 0.0078 & 0.19 & 0.065 & 0.0005 & 0.0062 \\
CatBoost & 4-family & 0.43 & 0.059 & 0.0006 & 0.0090 & 0.52 & 0.063 & 0.0007 & 0.0069 \\
CatBoost & fine-grained & 0.93 & 0.061 & 0.0008 & 0.0111 & 0.93 & 0.064 & 0.0009 & 0.0086 \\
XGBoost & binary & 0.44 & 0.055 & 0.0013 & 0.0058 & 0.56 & 0.056 & 0.0013 & 0.0057 \\
XGBoost & 4-family & 1.89 & 0.099 & 0.0049 & 0.0199 & 2.35 & 0.094 & 0.0064 & 0.0205 \\
XGBoost & fine-grained & 4.08 & 0.129 & 0.0124 & 0.0580 & 3.77 & 0.140 & 0.0130 & 0.0370 \\
LightGBM & binary & 1.12 & 0.173 & 0.0086 & 0.0064 & 1.12 & 0.172 & 0.0072 & 0.0070 \\
LightGBM & 4-family & 4.46 & 0.220 & 0.0519 & 0.0288 & 5.58 & 0.219 & 0.0557 & 0.0279 \\
LightGBM & fine-grained & 11.22 & 0.332 & 0.1508 & 0.0850 & 11.18 & 0.342 & 0.1751 & 0.0842 \\
Random forest & binary & 39.25 & 2.045 & 0.0101 & 0.0085 & 164.94 & 2.101 & 0.0226 & 0.0267 \\
Random forest & 4-family & 72.74 & 2.192 & 0.0137 & 0.0137 & 233.61 & 2.114 & 0.0235 & 0.0289 \\
Random forest & fine-grained & 136.52 & 2.072 & 0.0148 & 0.0219 & 325.56 & 2.091 & 0.0258 & 0.0353 \\
\midrule
Preprocessing & -- & 0.006 & 1.524 & 0.0025 & 0.0335 & 0.005 & 0.735 & 0.0010 & 0.0368 \\
\bottomrule
\end{tabular}

\end{table}

\subsection{Footprint}
\begin{figure}[t]
\centering
\includegraphics[width=\linewidth]{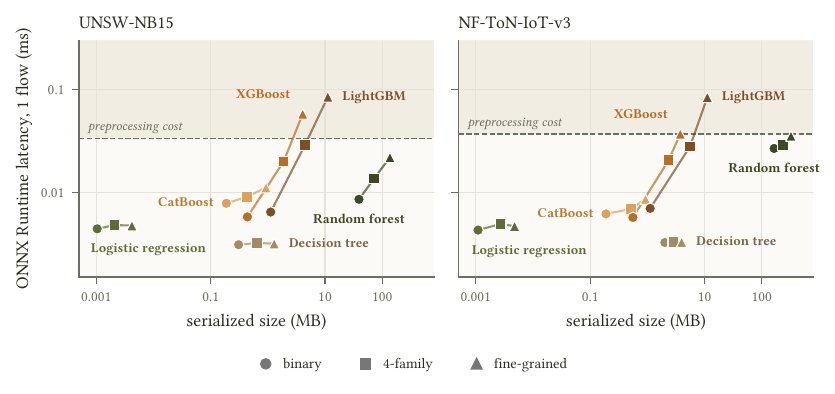}
\Description{Two log-log scatter plots of serialized model size in megabytes against ONNX Runtime latency at one flow per call, for UNSW-NB15 and NF-ToN-IoT-v3. Each model family is a line joining its binary, family-level and fine-grained models. Logistic regression and decision trees lie at the lowest latencies, random forests at the largest sizes, and the fine-grained XGBoost and LightGBM models above a dashed line marking the latency of the preprocessing transformer.}
\caption{Gateway footprint of the trained models, training seed 42: serialized
size against ONNX Runtime latency at one flow per call, one line per family
joining binary, family-level and fine-grained models. The dashed line is the
latency of the preprocessing transformer; models above it cost more than
preprocessing.}
\label{fig:footprint}
\end{figure}

Table~\ref{tab:footprint} gives the measurements and Figure~\ref{fig:footprint} plots size against ONNX Runtime latency. Random forests are more than an order of magnitude larger
than anything else (\RfMcMBU\,MB serialized and \RfMcRSSU\,MB resident for the
fine-grained model on UNSW-NB15; \RfMcMBT\,MB and \RfMcRSST\,MB on
NF-ToN-IoT-v3), whereas every other fine-grained model fits in 12\,MB and
CatBoost in 1\,MB. At one flow per call, the Python preprocessing
transformer costs \PreBoneU\,ms on UNSW-NB15 and \PreBoneT\,ms on
NF-ToN-IoT-v3, more than any model except the random forests; under ONNX
Runtime it costs \PreOrtU\,ms and \PreOrtT\,ms. At the same batch size, the fastest models cost nearly the same regardless of granularity. Under ONNX
Runtime, logistic regression takes \OrtLrBin\,ms binary and \OrtLrMc\,ms
fine-grained and the decision tree \OrtDtBin\,ms and \OrtDtMc\,ms, whereas
XGBoost takes \OrtXgbBin\,ms and \OrtXgbMc\,ms. Timing noise is small relative
to these gaps: over four independent probes the coefficient of variation of
the $b=1$ median is below \TimingCVmed\% for the median model and at most
\TimingCVmax\%. Serialized size varies by at most \SizeCVmax\% across training
seeds.

\begin{figure}[t]
\centering
\includegraphics[width=\linewidth]{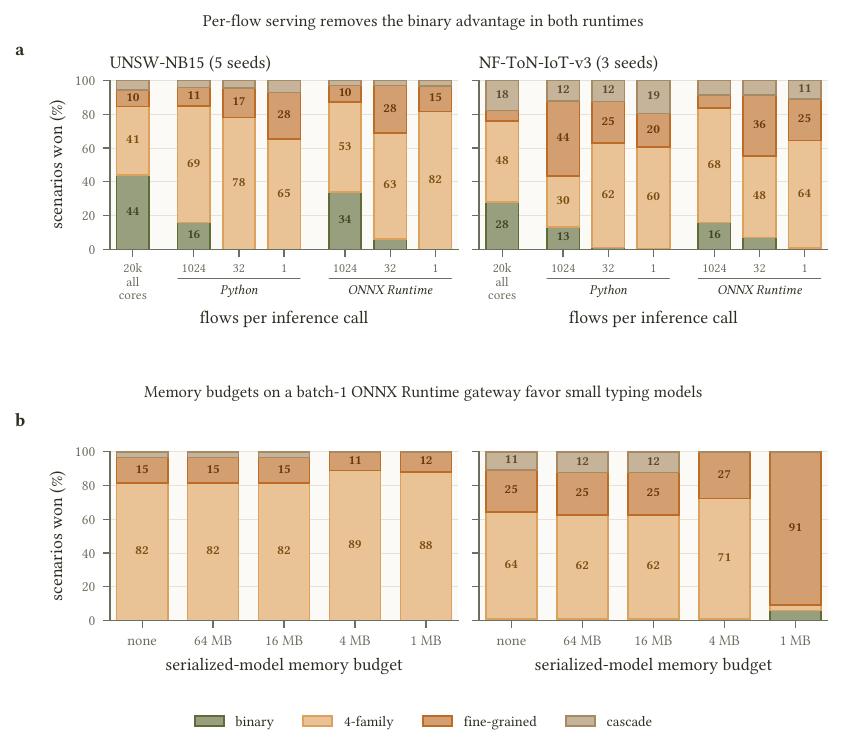}
\Description{Stacked bar charts of the share of scenarios won by each granularity. Panel a compares batch throughput on all cores with latency per flow at 1,024, 32 and 1 flows per call in the Python stack and in ONNX Runtime: the binary share is large under batch throughput and disappears at one flow per call, where family-level detectors win most scenarios. Panel b shows the map at one flow per call under memory budgets from none to 1 MB; family-level detectors keep most scenarios on UNSW-NB15, and on NF-ToN-IoT-v3 fine-grained models take most scenarios at 1 MB.}
\caption{The regime map at $\delta=0.2$ recomputed under gateway latency.
(a)~Share of scenarios won by each granularity when the latency axis is the
pool's batch throughput measurement (leftmost bar) or the latency per flow on one thread at 1{,}024, 32 and 1 flows per call, in the Python stack and
in ONNX Runtime. (b)~The same map at one flow per call under ONNX Runtime
after removing configurations whose serialized size exceeds a memory budget.
Means over 5 (UNSW-NB15) and 3 (NF-ToN-IoT-v3) training seeds.}
\label{fig:gateway}
\end{figure}

\begin{figure}[t]
\centering
\includegraphics[width=\linewidth]{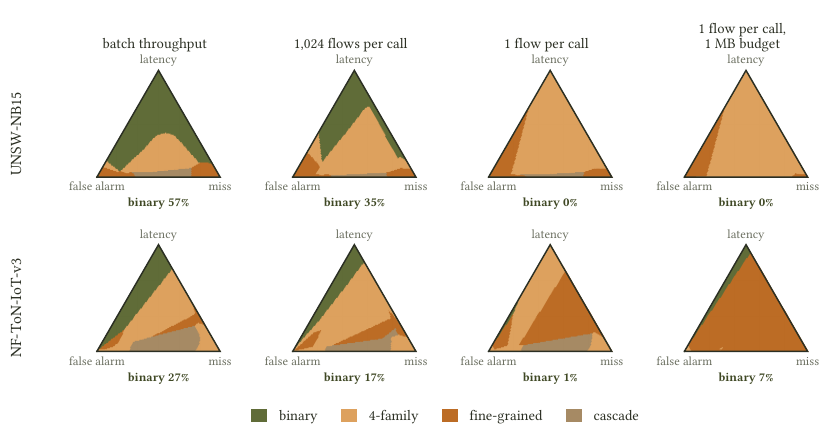}
\Description{Eight triangles in two rows, UNSW-NB15 above and NF-ToN-IoT-v3 below, and four columns: batch throughput, 1,024 flows per call, 1 flow per call, and 1 flow per call with a 1 megabyte memory budget. The corners of each triangle are the weights on false alarms, misses and latency, and each point is colored by the granularity of the cheapest configuration. Under batch throughput the binary region covers the latency corner and 57 percent of the UNSW-NB15 triangle and 27 percent of the NF-ToN-IoT-v3 triangle. It shrinks at 1,024 flows per call and is absent or nearly absent at 1 flow per call, where 4-family detectors cover most of the UNSW-NB15 triangle and 4-family and fine-grained detectors share the NF-ToN-IoT-v3 triangle. With the 1 megabyte budget, fine-grained detectors cover almost all of the NF-ToN-IoT-v3 triangle.}
\caption{The regime map at $\delta=0.2$ drawn on the weight simplex, training seed 42. The corners are the weights on false alarms ($\alpha$), misses ($\beta$) and latency ($\gamma$); each point is colored by the granularity of the cheapest configuration, and under the uniform prior the area of a color is its share of cost scenarios. Columns: the pool's batch throughput latency, latency per flow under ONNX Runtime at 1{,}024 and at one flow per call, and one flow per call with a 1\,MB memory budget. Shares differ from the means over seeds in Table~\ref{tab:gateway}.}
\label{fig:ternary}
\end{figure}

\begin{table}[t]
\caption{Share of scenarios (\%) won by each granularity at $\delta=0.2$ as
the latency axis is redefined, mean $\pm$ sd over training seeds. Latencies per flow are measured on one thread; ``+ preprocessing'' adds the transformer's cost per flow at one flow per call.}
\label{tab:gateway}
\footnotesize\setlength{\tabcolsep}{2pt}
\resizebox{\linewidth}{!}{\begin{tabular}{lcccccccc}
\toprule
 & \multicolumn{4}{c}{UNSW-NB15 (5 seeds)} & \multicolumn{4}{c}{NF-ToN-IoT-v3 (3 seeds)} \\
\cmidrule(lr){2-5}\cmidrule(lr){6-9}
Latency axis & binary & 4-family & fine-grained & cascade & binary & 4-family & fine-grained & cascade \\
\midrule
batch 20k, all cores (pool) & 44.0\,$\pm$\,24.7 & 40.7\,$\pm$\,25.3 & 9.6\,$\pm$\,1.5 & 5.7\,$\pm$\,0.7 & 28.1\,$\pm$\,1.1 & 48.1\,$\pm$\,3.4 & 6.1\,$\pm$\,4.7 & 17.7\,$\pm$\,0.7 \\
Python, batch 1024 & 15.9\,$\pm$\,9.2 & 68.9\,$\pm$\,10.1 & 11.1\,$\pm$\,1.8 & 4.1\,$\pm$\,0.2 & 13.4\,$\pm$\,0.9 & 30.1\,$\pm$\,34.6 & 44.3\,$\pm$\,33.2 & 12.2\,$\pm$\,1.7 \\
Python, batch 32 & 0.0\,$\pm$\,0.0 & 78.1\,$\pm$\,3.9 & 17.4\,$\pm$\,3.8 & 4.5\,$\pm$\,0.2 & 1.1\,$\pm$\,1.2 & 61.7\,$\pm$\,24.5 & 24.7\,$\pm$\,22.2 & 12.4\,$\pm$\,1.7 \\
Python, batch 1 & 0.0\,$\pm$\,0.0 & 65.3\,$\pm$\,6.0 & 27.7\,$\pm$\,6.3 & 7.0\,$\pm$\,0.5 & 0.6\,$\pm$\,0.9 & 60.1\,$\pm$\,22.8 & 19.9\,$\pm$\,20.1 & 19.4\,$\pm$\,3.0 \\
Python, batch 1 + preprocessing & 0.0\,$\pm$\,0.0 & 23.4\,$\pm$\,4.9 & 52.1\,$\pm$\,4.2 & 24.4\,$\pm$\,1.2 & 0.1\,$\pm$\,0.2 & 50.1\,$\pm$\,6.6 & 8.9\,$\pm$\,6.1 & 40.8\,$\pm$\,6.1 \\
ONNX Runtime, batch 1024 & 33.9\,$\pm$\,1.5 & 53.3\,$\pm$\,1.8 & 9.8\,$\pm$\,0.2 & 2.9\,$\pm$\,0.2 & 15.8\,$\pm$\,1.1 & 68.1\,$\pm$\,8.1 & 7.6\,$\pm$\,5.2 & 8.4\,$\pm$\,2.1 \\
ONNX Runtime, batch 32 & 6.0\,$\pm$\,0.5 & 63.0\,$\pm$\,1.2 & 28.0\,$\pm$\,0.5 & 2.9\,$\pm$\,0.2 & 7.0\,$\pm$\,1.1 & 48.2\,$\pm$\,19.5 & 36.1\,$\pm$\,17.0 & 8.7\,$\pm$\,1.6 \\
ONNX Runtime, batch 1 & 0.0\,$\pm$\,0.0 & 81.7\,$\pm$\,1.0 & 14.9\,$\pm$\,0.8 & 3.4\,$\pm$\,0.2 & 0.9\,$\pm$\,0.2 & 63.5\,$\pm$\,22.9 & 24.8\,$\pm$\,20.9 & 10.8\,$\pm$\,1.9 \\
ONNX Runtime, batch 1 + preprocessing & 0.0\,$\pm$\,0.0 & 70.3\,$\pm$\,1.2 & 25.2\,$\pm$\,1.0 & 4.5\,$\pm$\,0.3 & 0.8\,$\pm$\,0.4 & 55.7\,$\pm$\,19.5 & 25.9\,$\pm$\,16.7 & 17.5\,$\pm$\,2.5 \\
\bottomrule
\end{tabular}
}
\end{table}

\subsection{Flows per Call}
Figure~\ref{fig:gateway}a and Table~\ref{tab:gateway} recompute the map with
the latency axis replaced by each gateway measurement. Figure~\ref{fig:ternary} draws the same map
on the weight simplex for one training seed. Under batch throughput
the binary share is \GwUPoolBin\% on UNSW-NB15 and \GwTPoolBin\% on
NF-ToN-IoT-v3. At 1{,}024 flows per call on one thread it is \GwUPyKBin\% and
\GwTPyKBin\% in the Python stack, \GwUOrtKBin\% and \GwTOrtKBin\% under ONNX
Runtime. At 32 flows per call it is \GwUOrtTtBin\% and \GwTOrtTtBin\% under ONNX
Runtime; at one flow per call it is \GwUPyOneBin\% and \GwTPyOneBin\% in Python
and \GwUOrtOneBin\% and \GwTOrtOneBin\% under ONNX Runtime. Charging the
preprocessing transformer as well does not restore it. The binary advantage
in the batch throughput map is therefore a throughput advantage: in a batch,
a binary tree ensemble does a fraction of the work of a fine-grained one, and
scenarios that weight latency go to it. When each flow is served alone, those
scenarios go to the fastest models, logistic regression and the
decision tree. For these, the cost per call is nearly the same at every
granularity, so a configuration that also names the attack costs almost
nothing more on the latency axis and wins on the triage axis. The effect is
not an artifact of the Python call overhead: ONNX Runtime cuts the cost per
call by an order of magnitude and the ordering is unchanged. The column at 1{,}024 flows per call does move (\GwUPyKBin\% against \GwUOrtKBin\% on UNSW-NB15), so the
batch size at which the binary share recovers depends on the runtime, and we
report it as a deployment parameter rather than a constant.

Which typing granularity takes the share that binary detectors lose differs by
domain and is less stable. On UNSW-NB15 at one flow per call it is the
family-level detectors (\GwUOrtOneFam\%), consistently across seeds. On
NF-ToN-IoT-v3 the split between family-level (\GwTOrtOneFam\%) and nine-class
(\GwTOrtOneMC\%) varies by tens of percentage points across seeds and across
timing repeats, so this split is not a stable result.

\subsection{Memory Budgets}
Figure~\ref{fig:gateway}b filters the pool to configurations whose serialized
size fits a budget before recomputing the map at one flow per call under ONNX
Runtime. In the reference pool, a 16\,MB budget removes the random forests of 100 trees and the cascades built on them. A 4\,MB budget also removes the
fine-grained LightGBM and all cascades (\BudUFourN{} configurations remain on
UNSW-NB15), and the family-level share rises to \BudUFourFam\% there and
\BudTFourFam\% on NF-ToN-IoT-v3. At 1\,MB the UNSW-NB15 pool contains only
logistic regression, decision trees, CatBoost and binary XGBoost, and the
family-level share is \BudUOneFam\%. On NF-ToN-IoT-v3, whose decision trees
exceed 1\,MB, the nine-class CatBoost models take \BudTOneMC\% at that budget
and binary models \BudTOneBin\%. A memory budget is thus a second
deployment parameter that changes the answer, and in the IoT domain its effect
is not monotone in granularity.

\subsection{Does a Budget Exclude Families or Capacity?}
The pool's hyperparameters are fixed, so a budget that removes random forests
might be excluding a family that a smaller forest would have kept in the pool.
To separate the two, smaller variants are added to the pool of seed 42 in both
domains (random forests of 10 and 25 trees, boosters of 40 and 80 rounds, and
decision trees capped at depth 8 and 12), scored and probed in the same way,
and the budget map is recomputed at one flow per call (Appendix~\ref{app:slim}). On UNSW-NB15
the fine-grained forest with 10 trees is \RfTenMcMBU\,MB, fits a 16\,MB budget, and
wins scenarios there that the forest of 100 trees could not enter. On
NF-ToN-IoT-v3 it is \RfTenMcMBT\,MB, fits only the 64\,MB budget, and wins
scenarios there. A budget therefore removes model capacity rather than a whole family, since the forest returns as soon as a version of it fits. On UNSW-NB15 the variants
take \SlimUwinInf\% of scenarios without a budget, \SlimUwinFour\% at 4\,MB and
\SlimUwinOne\% at 1\,MB, and the family-level detectors keep a majority of
scenarios (\RefUFamInf$\to$\SlimUFamInf\% unbudgeted,
\RefUFamFour$\to$\SlimUFamFour\% at 4\,MB, \RefUFamOne$\to$\SlimUFamOne\%
at 1\,MB).

On NF-ToN-IoT-v3 one variant changes the map. A decision tree capped at depth 12 halves the unconstrained tree's benign false positive rate
(\DtFprT$\to$\DtTwelveFprT) at nearly the same typing recall
(\DtTypeT$\to$\DtTwelveTypeT), wins \SlimTwinInf\% of scenarios, and moves
the fine-grained share from \RefTMCInf\% to \SlimTMCInf\%. At 1\,MB it
replaces the logistic regression screeners, and the binary share falls from
\RefTBinOne\% to \SlimTBinOne\%. The map therefore also depends on the model
capacities offered to it, so on the IoT domain the split between family and
fine granularity depends on the pool as well as on the seed. The variants
do not change two results: the binary share at one flow per call stays below
\SlimBinMaxOne\% in both domains, and the leaderboard model's share below
\SlimLBmax\%.

\subsection{From Flows per Call to Flows per Second}
\label{sec:arrival}
A gateway that must return each verdict within a deadline $D$ can accumulate
at most the flows that arrive while it waits. With arrivals at a mean rate
$\lambda$, filling a batch of $b$ flows takes $(b-1)/\lambda$ on average, so the
largest batch it can form is the largest $b$ with
$T(b)+(b-1)/\lambda\le D$ and $T(b)\le b/\lambda$, where $T(b)$ is the
measured call time on one thread at batch $b$ (interpolated linearly in $\log b$ between $b\in\{1,32,1024\}$). Because $T(b)$ is small for every model in
the pool, the deadline sets the bound. At $D=100$\,ms the median model
under ONNX Runtime can batch \ArrHundredB{} flows at 100 flows/s,
\ArrThousandB{} at 1{,}000 flows/s and \ArrTenKB{} at 10{,}000 flows/s, with
the same values under the Python stack. An IoT gateway seeing hundreds of
flows per second can therefore batch fewer than \ArrThousandB{} flows, far
from the 1{,}024 column of Figure~\ref{fig:gateway}a whatever its runtime, and
reaches that column only above about 10{,}000 flows/s. At these rates
throughput constrains only the slowest models: the slowest fine-grained model
saturates one core at \SatSlowPy{} flows/s in Python and \SatSlowOrt{} under
ONNX Runtime, and the median model at about \SatMedOrt{}k flows/s.

\subsection{Energy on Gateway Boards}
\label{sec:energy}
On a gateway that runs from a battery or a harvested supply, the detector draws
on the same energy store as sensing and communication. Where the store cannot
be replaced or recharged, as for underwater nodes~\cite{akyildiz2005underwater},
the detector's energy shortens the deployment itself~\cite{anastasi2009energy}.
A board with idle power $P_\text{idle}$ runs for $C/P_\text{idle}$ on a battery
of capacity $C$; a detector that adds $P_\text{add}$ shortens this by the
fraction $P_\text{add}/(P_\text{idle}+P_\text{add})$, whatever the capacity. We
report energy per flow, the power it adds at a given arrival rate, and this
share of battery life.

Published IoT intrusion detectors are benchmarked on such boards: Kitsune on
one core of a Raspberry~Pi~3B~\cite{mirsky2018kitsune} and Realguard on a
Pi~4B gateway~\cite{nguyen2022realguard}. We measure energy on two of them,
the Pi~4B and the newer Pi~5, with the supply and protocol of
Section~\ref{sec:gwsetup}.

We compare the measurements with a \emph{published-data estimate}, which
charges a detector the power of the core it keeps busy for the time it keeps
it busy: the power of a Raspberry Pi standing in for a home gateway can be
estimated from its CPU and network utilization alone, within 3.3\%
RMSE~\cite{kaup2014powerpi}. A configuration with latency per flow $\ell$ on
the laptop core then spends $E_d=s_d\,\Delta P_d\,\ell$ per flow on board $d$,
where $s_d$ is the ratio of Geekbench~6 single-core
scores~\cite{geekbench6,rpi2023bench} and $\Delta P_d$ is a quarter of the
difference between published idle and four-core stress
power~\cite{pidramble,geerling2024pi5}.

The measured Pi~4B (Table~\ref{tab:energy}) idles at \EnIdleFour\,W (standard deviation \EnMeasIdleSd\,mW
over \EnMeasNseg{} idle references). One core serving a detector adds
\EnMeasDpMin--\EnMeasDpMax\,W (median \EnMeasDpMed\,W), against the
\EnDpFour\,W that the published-data estimate assigns this board. The added power rises with the
cost per flow (Spearman $\rho=\EnMeasDpRho$ over the configurations) and differs
between families ($p=\EnMeasFamP$, Kruskal--Wallis), from \EnMeasDpLrDt\,W for
logistic regression and decision trees to \EnMeasDpXgb\,W for XGBoost, but not
between granularities ($p=\EnMeasGranP$). At one flow per call the board is
\EnMeasSlowOne{} times slower than the laptop core (median over configurations,
range \EnMeasSlowOneLo--\EnMeasSlowOneHi; Geekbench ratio \EnSlowFour), and
\EnMeasSlowTt{} and \EnMeasSlowTk{} times slower per flow at 32 and 1{,}024
flows per call. At one flow per call the measured energy of a model is
\EnMeasRatioLo--\EnMeasRatioHi{} times its published-data estimate (median
\EnMeasRatio), and the two order the configurations alike (Spearman
$\rho=\EnMeasRho$).

The measured Pi~5 idles at \EnIdleFive\,W. After any activity it stays
\EnPlatStepFive\,W above this level for \EnPlatSecFive\,s before it settles.
The Pi~4B shows no such plateau. The idle reference of the Pi~5 is therefore
the settled level at the end of each idle window; the \EnMeasNinterpFive{} idle windows of the NF-ToN-IoT-v3
family-level random forest do not settle and take the settled level of the
neighboring windows. One core serving a
detector adds \EnMeasDpMinFive--\EnMeasDpMaxFive\,W (median
\EnMeasDpMedFive\,W; published-data estimate \EnDpFive\,W), again differing between families
($p=\EnMeasFamPFive$) but not between granularities ($p=\EnMeasGranPFive$).
The board is \EnMeasSlowOneFive{} times slower than the laptop core at one
flow per call (range \EnMeasSlowOneLoFive--\EnMeasSlowOneHiFive; Geekbench
ratio \EnSlowFive) and \EnMeasSlowTtFive{} and \EnMeasSlowTkFive{} times slower
per flow at 32 and 1{,}024 flows per call, and the measured energy of a model
is \EnMeasRatioLoFive--\EnMeasRatioHiFive{} times its published-data estimate (median
\EnMeasRatioFive; Spearman $\rho=\EnMeasRhoFive$).

On both measured boards the slowdown shrinks as the batch grows. Because the
published-data estimate applies the single-flow slowdown at every batch size, it overstates the
power added under batching \EnMeasOverLo--\EnMeasOverHi-fold at 1{,}000
flows/s. Under that estimate $E_d$ is $\ell$ times a constant. On the measured boards the
added power varies across configurations, but within a narrow interval, which
is the condition of Proposition~\ref{prop:energy}.

\begin{figure}[t]
\centering
\includegraphics[width=\linewidth]{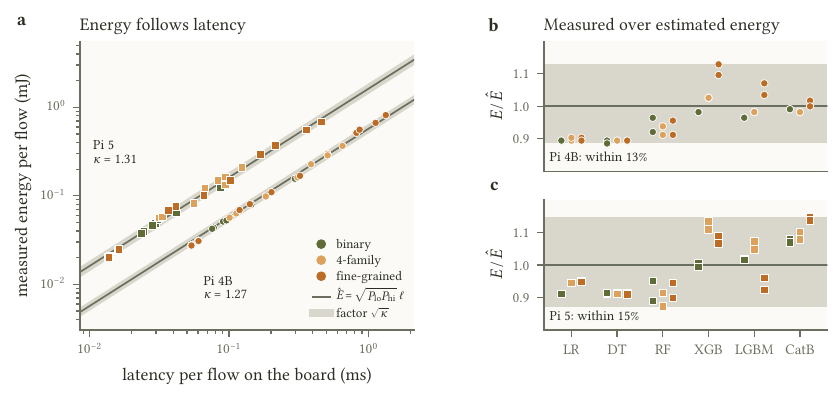}
\Description{Three panels. Panel a is a log-log scatter plot of measured energy per flow in millijoules against latency per flow on the board in milliseconds for 36 trained configurations on each of a Raspberry Pi 4B and a Pi 5. The points of each board lie along a straight line of slope one, the latency-based estimate, inside a narrow shaded band, with the Pi 5 line above the Pi 4B line. Panels b and c plot the ratio of measured to estimated energy by model family for the Pi 4B and the Pi 5. All points lie inside a shaded band of plus or minus 13 percent on the Pi 4B and 15 percent on the Pi 5; logistic regression and decision trees sit near 0.9 and the boosted ensembles near or above 1, and within a family the three granularities lie close together.}
\caption{Validation of the latency-based energy model on the two measured boards, one point per trained configuration (two domains, six families, three granularities; one flow per call under ONNX Runtime). (a)~Measured energy per flow against latency per flow on the board; the line is the estimate $\hat E=\sqrt{P_{\mathrm{lo}}P_{\mathrm{hi}}}\,\ell$ of Proposition~\ref{prop:energy} and the band its factor $\sqrt{\kappa}$. (b,\,c)~Ratio of measured to estimated energy by model family on the Pi~4B and the Pi~5, with the same band. The ratio differs between families and not between granularities.}
\label{fig:energymodel}
\end{figure}

On the Pi~4B and Pi~5, $\kappa$ is \EnPropRhoFour{} and \EnPropRhoFive, so the
latency on the board estimates the energy per flow within \EnPropErrFour\% and
\EnPropErrFive\% by clause~(i) (Figure~\ref{fig:energymodel}). By clause~(ii), latency alone orders by energy
\EnPropCertFour{} and \EnPropCertFive\% of the \EnPropPairs{} pairs of trained
models; among the remaining pairs, whose latencies differ by less than $\kappa$,
\EnPropFlipFour{} and \EnPropFlipFive{} are ordered differently by energy. With $R$ at least
\EnPropRFour{} and \EnPropRFive{} decades, clause~(iii) bounds the shift of any coordinate by
\EnPropBoundFour{} and \EnPropBoundFive{} of the axis range; the shares of the
regime map move by at most \EnInvMaxMeas{} percentage points. A power law fitted
on each board, $E\propto\ell^{\beta}$, has $\beta=\EnPropBetaFour$ and
\EnPropBetaFive{} (median error \EnPropBetaErrFour{} and \EnPropBetaErrFive\%):
heavier models draw slightly more power. A board therefore needs its idle power
and the added power of a few configurations spanning the model families to fix
$\kappa$; its latency measurements then carry the energy comparison. Energy
enters the choice through its absolute scale and through power budgets.

\begin{table}[t]
\caption{Gateway boards and energy per flow, measured on each board: idle and
four-core burst power, the range over configurations of $\Delta P$, the power
of one active core above idle, and the median single-core slowdown $s$
relative to the laptop core at one flow per call with its range over
configurations. $^{\ddagger}$Modeled. Trained models: every family and
granularity at one flow per call with preprocessing, both main domains. Local
judge: one thread.}
\label{tab:energy}
\footnotesize\setlength{\tabcolsep}{2.6pt}
\resizebox{\linewidth}{!}{\begin{tabular}{llccccccc}
\toprule
 & & RAM & idle / load & $\Delta P$ per & slowdown & \multicolumn{2}{c}{trained model (mJ)} & local judge \\
Board & CPU & (GB) & (W) & core (W) & $s$ [range] & ONNX RT & Python & Qwen (J) \\
\midrule
Pi 4B & 4$\times$Cortex-A72 @1.5--1.8\,GHz & 8 & \EnIdleFour{} / \EnMeasLoad & \EnMeasDpMin--\EnMeasDpMax & \EnMeasSlowOne{} [\EnMeasSlowOneLo, \EnMeasSlowOneHi] & \EnOrtMinFour--\EnOrtMaxFour & \EnPyMinFour--\EnPyMaxFour$^{\ddagger}$ & \EnQwenFour{}$^{\ddagger}$ \\
Pi 5 & 4$\times$Cortex-A76 @2.4\,GHz & 8 & \EnIdleFive{} / \EnMeasLoadFive & \EnMeasDpMinFive--\EnMeasDpMaxFive & \EnMeasSlowOneFive{} [\EnMeasSlowOneLoFive, \EnMeasSlowOneHiFive] & \EnOrtMinFive--\EnOrtMaxFive & \EnPyMinFive--\EnPyMaxFive$^{\ddagger}$ & \EnQwenFive{}$^{\ddagger}$ \\
\bottomrule
\end{tabular}
}
\end{table}

\begin{figure}[t]
\centering
\includegraphics[width=\linewidth]{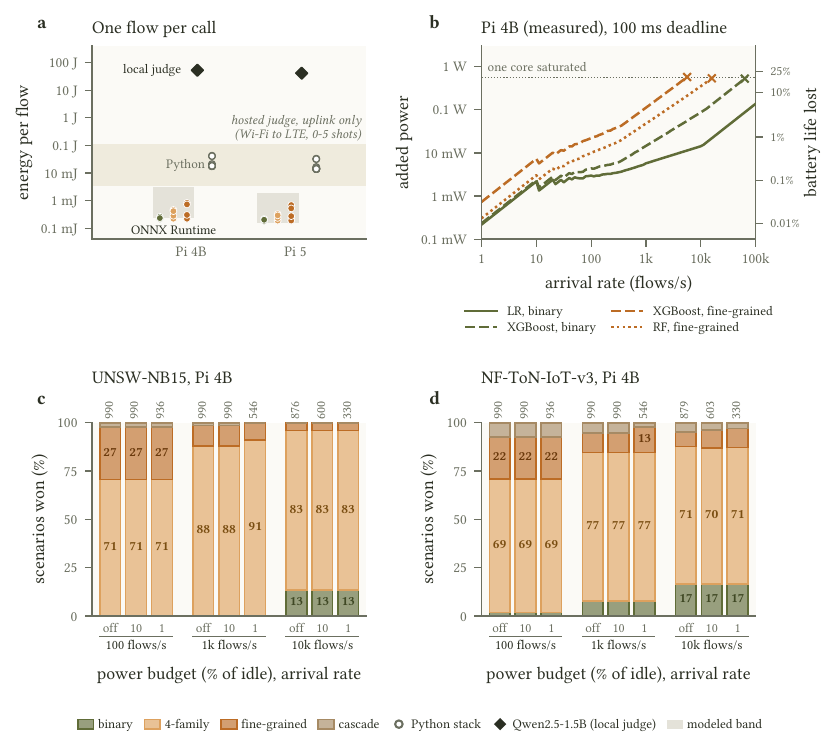}
\Description{Four panels on gateway energy. Panel a plots energy per flow on a log scale for the Raspberry Pi 4B and Pi 5: trained models under ONNX Runtime lie below 1 millijoule, the Python stack near 10 millijoules, and the local language-model judge near 50 joules. Panel b plots the power added to the Pi 4B against arrival rate for four models, with a right axis giving the share of battery life lost and crosses where one core saturates. Panels c and d are stacked bar charts of the regime map on the Pi 4B at 100, 1,000 and 10,000 flows per second with no power budget and with budgets of 10 and 1 percent of idle power; family-level detectors win most scenarios throughout.}
\caption{Energy on two gateway boards, measured on a Raspberry~Pi~4B and a
Pi~5. (a)~Energy per flow at one flow per call: trained models under ONNX Runtime with preprocessing (UNSW-NB15,
every family, colored by granularity) and the range the published-data estimate
gives (gray), the Python stack (open circles, modeled), the local judge on one thread (Qwen2.5-1.5B,
diamond; modeled) and the uplink energy of the hosted judge from zero to five
examples per class over Wi-Fi or LTE (band). (b)~Power added to the Pi~4B as the
arrival rate grows, from its measured latency and power, each model served at the largest batch that meets a
100\,ms deadline; a cross marks the rate at which one core no longer keeps up,
and the right axis gives the share of battery life the detector takes,
$P_\text{add}/(P_\text{idle}+P_\text{add})$. (c,\,d)~Regime map on the
Pi~4B, with measured latency and power, at three arrival rates with no power budget (off) and with the added
power capped at 10\% and 1\% of idle power; the number above each bar is the
count of configurations left in the pool, means over 5 and 3 training seeds
with the board timings of one seed. Panels (b)--(d) show the Pi~4B; Section~\ref{sec:energy}
gives the Pi~5 values.}
\label{fig:energy}
\end{figure}

At one flow per call under ONNX Runtime, with preprocessing included, a
trained configuration spends \EnOrtMinFour--\EnOrtMaxFour\,mJ per flow on the
Pi~4B and \EnOrtMinFive--\EnOrtMaxFive\,mJ on the Pi~5
(Figure~\ref{fig:energy}a). The preprocessing transformer accounts for
\EnPreFour\,mJ of this on the Pi~4B (NF-ToN-IoT-v3; the board time of the
UNSW-NB15 transformer is its laptop time scaled by the slowdown of the
NF-ToN-IoT-v3 transformer) and \EnPreFive\,mJ on the Pi~5. Label granularity costs energy only in the boosted
ensembles: on the Pi~4B fine-grained XGBoost and LightGBM spend \EnXgbRatio{}
and \EnLgbRatio{} times the energy of their binary versions, whereas logistic
regression and decision trees spend at most \EnLrDtPct\% more at any
granularity. Under the published-data estimate, the Python stack spends a median \EnPyOrtRatio{} times as much
per flow and keeps up with at most \EnPySatFour{} and \EnPySatFive{} flows/s
on one core of the two boards, so serving flows one
at a time on such a board requires a compiled runtime.

Figure~\ref{fig:energy}b gives the power a detector adds to the Pi~4B, which idles
at \EnIdleFour\,W, when each model is served at the largest batch that meets a
100\,ms deadline. Batching lowers the energy per flow of binary logistic
regression \EnLrBatchGain-fold between 1 and 1{,}000 flows/s. At 1{,}000
flows/s binary logistic regression adds \EnPwLrBin\,mW (\EnPwPctLrBin\% of idle
power) and binary XGBoost \EnPwXgbBin\,mW, whereas fine-grained XGBoost and
LightGBM add \EnPwXgbFine{} and \EnPwLgbFine\,mW (\EnPwPctXgbFine{} and
\EnPwPctLgbFine\% of idle power) and saturate the core near \EnSatXgbFine{}
and \EnSatLgbFine{} flows/s. On a battery these detectors take
\EnLifeLrBin\% (binary logistic regression), \EnLifeXgbBin\% (binary XGBoost),
\EnLifeRfFine\% (fine-grained random forest), \EnLifeXgbFine\% (fine-grained
XGBoost) and \EnLifeLgbFine\% (fine-grained LightGBM) of the Pi~4B's operating
life. One core kept fully busy takes \EnLifeCore\% of the Pi~4B's life. On
the Pi~5 the same five take \EnLifeLrBinFive, \EnLifeXgbBinFive,
\EnLifeRfFineFive, \EnLifeXgbFineFive{} and \EnLifeLgbFineFive\% with the board
already awake. A detector that wakes the Pi~5 more often than every
\EnPlatSecFive\,s also holds it at its post-activity level, which alone takes
\EnPlatLifeFive\% of the board's life whatever the model
(\EnLifeWakeLoFive--\EnLifeWakeHiFive\% in total for the five). The share grows as
idle power falls, so the same detector costs a lower-power node a larger part
of its deployment.

A budget on the power the detector may add is therefore a third deployment
parameter. We recompute the map with every configuration served at its
deadline batch on the board, configurations that cannot keep up on one core
removed, and the added power with the board awake capped at 1, 5, 10 or 25\% of
idle power. The
axes keep the scale of the map at one flow per call on the same board. As the arrival rate grows, the
boosted fine-grained models leave the pool first. At 1{,}000 flows/s a 1\%
budget removes on both boards every random forest and every fine-grained boosted
ensemble and keeps the binary boosters, and at 10{,}000 flows/s only logistic
regression and decision trees remain.

The typing models keep the map. On the Pi~4B the
family-level share on UNSW-NB15 is \EnMapFamHund, \EnMapFamThou{} and
\EnMapFamTenk\% at 100, 1{,}000 and 10{,}000 flows/s (binary \EnMapBinHund,
\EnMapBinThou{} and \EnMapBinTenk\%), and \EnMapFamThouOne\% at 1{,}000 flows/s
under the 1\% budget; on the Pi~5 it is \EnMapFamHundFive, \EnMapFamThouFive{}
and \EnMapFamTenkFive\% (binary \EnMapBinHundFive, \EnMapBinThouFive{} and
\EnMapBinTenkFive\%). Over both boards and all budgets at 1{,}000 flows/s or
more, family-level
detectors win \EnFamMinU--\EnFamMaxU\% (UNSW-NB15) and \EnFamMinT--\EnFamMaxT\%
(NF-ToN-IoT-v3) of scenarios and binary detectors at most \EnBinMaxU\% and
\EnBinMaxT\%, apart from budgets so tight that only binary logistic regression
fits. The binary share rises with the arrival rate because batching separates
the cost per flow by granularity again, the mechanism behind the 1{,}024
column of Figure~\ref{fig:gateway}a. The leaderboard model wins at most
\EnLBmax\% of scenarios. Like a memory budget, a power budget removes model
capacity; it does not hand the map back to binary detectors.

\subsection{What Survives}
\begin{figure}[t]
\centering
\includegraphics[width=\linewidth]{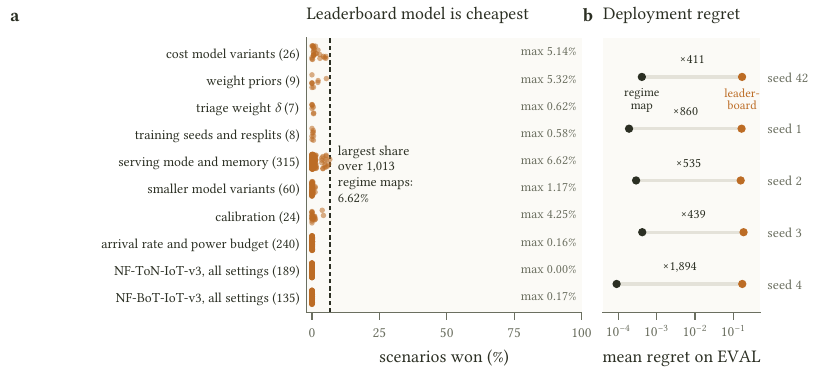}
\Description{Two panels. Panel a is a strip plot with ten rows, one per group of regime maps: cost model variants, weight priors, triage weight, training seeds and resplits, serving mode and memory, smaller model variants, calibration, arrival rate and power budget, and all settings of NF-ToN-IoT-v3 and of NF-BoT-IoT-v3. The horizontal axis is the share of scenarios won by the leaderboard model, from 0 to 100 percent. Every point lies at the far left, and a dashed line marks the largest share over all 1,013 maps, 6.62 percent. Panel b shows, for each of five training seeds, the mean deployment regret of the regime map and of the leaderboard model on a log scale; the leaderboard model's regret is 411 to 1,894 times larger.}
\caption{The macro-F1 leaderboard model across the settings of this paper. (a)~Share of cost scenarios in which it is the cheapest configuration, one point per regime map, grouped by what was varied (number of maps in parentheses; UNSW-NB15 unless a row names another domain); the dashed line is the largest share over all maps. (b)~Mean deployment regret on EVAL of the configuration the regime map selects on SELECT and of the leaderboard model, per training seed, with their ratio.}
\label{fig:leaderboard}
\end{figure}

Under every latency definition and budget, the leaderboard model is
cheapest in at most \GwLBmaxUtwo\% of scenarios at $\delta=0.2$ and
\GwLBmaxUone\% at $\delta=0.1$ for any UNSW-NB15 seed, and in \GwLBmaxT\% on
NF-ToN-IoT-v3. With serialized size added as a fifth axis, the Pareto front at
one flow per call contains at least \FrontFiveUNSWmin{} (UNSW-NB15) and
\FrontFiveTonMin{} (NF-ToN-IoT-v3) configurations and always includes binary,
family-level and fine-grained members: no granularity is excluded by the dominance test on any gateway measurement.
Appendix~\ref{app:front} shows the composition of the front.
Figure~\ref{fig:leaderboard} collects the leaderboard model's share over 1{,}013 regime maps computed in this paper, together with the deployment regret of Section~\ref{sec:regret}.

\section{Advantages of ML over LLM Detectors}
\label{sec:judge}

Language models and System-1 decision models have been proposed as detectors that name attacks without task-specific training (Section~\ref{sec:related}). The two judges of Section~\ref{sec:judges} both take natural-language input, which is the sense in which the section title calls them LLM detectors: Qwen2.5-1.5B is a generative language model, whereas Jev is a decision model that, like a language model, reads natural-language input but returns typed answers with probabilities instead of generated text~\cite{typesafe2026jev}. In the deployment setting studied here, the conventional machine-learning detectors of the pool hold three advantages over these two judges: they detect and name minority attacks better at every false positive budget, the weight-free exclusion test leaves the judges no configuration that a cost would select, and they meet the gateway's memory, latency, and energy budgets by orders of magnitude. This section summarizes the evidence.

\begin{figure*}[t]
\centering
\includegraphics[width=\textwidth]{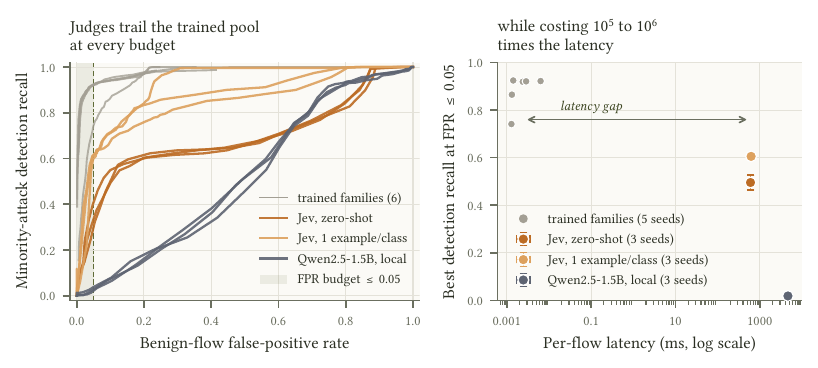}
\Description{Two panels. The left panel plots minority attack detection recall against benign false positive rate: the curves of the six trained families rise steeply and exceed 0.9 at a false positive rate of 0.05, the hosted judge curves lie lower, and the local language model lies near the diagonal. The right panel plots the best detection recall at a false positive rate of at most 0.05 against latency per flow on a log scale: trained families sit near 0.9 at about 0.001 milliseconds, while the judges sit at 0.6 or below at hundreds to thousands of milliseconds.}
\caption{UNSW-NB15. Left: minority attack detection recall against benign
false positive rate for the binary threshold families of the six trained
families (gray; seed 42, thresholds down to $\tau=0.001$) and for every
sampling seed of the hosted zero-shot and $k=1$ arms and
Qwen2.5-1.5B. Right: best
minority detection recall at $\FPR\le0.05$ against median latency per flow,
mean $\pm$ sd over 5 training seeds (gray) or 3 sampling seeds (judges).
Hosted latency is that of the pinned service version and varies across
measurements by up to a factor of 1.6; Qwen2.5-1.5B runs on one CPU thread.}
\label{fig:judge}
\end{figure*}

\paragraph{Detection and typing.} Figure~\ref{fig:judge} compares the best attainable minority detection recall under a benign false positive budget. At $\FPR\le0.05$ the trained pool reaches detection \UtrDetFive{} and typing \UtrTypeFive; the best judge arm reaches \UfsDetFive{} and \UfsTypeFive. No zero-shot judge names a single minority attack correctly at this budget in any run, and the open language model ranks attacks below benign flows (AUC \UqwenAUC). In-context examples improve the hosted judge's ranking (AUC \ShotZAUC{} zero-shot and \ShotOAUC{} with one example per class; Appendix~\ref{app:shots}) but leave its typing recall at most about a third of the pool's. On NF-ToN-IoT-v3, where the pool names minority attacks far more easily (\TtrTypeFive{} at $\FPR\le0.05$), the zero-shot hosted judge ranks benign telemetry above attacks (AUC \TzsAUC), and the language model names no minority attack correctly at any threshold.

\paragraph{Exclusion.} A judge configuration is nondegenerate when its benign false positive rate and its minority miss are both below 0.5. Across all \NjudgeRuns{} judge runs in the two domains, the weight-free exclusion test leaves no nondegenerate undominated configuration in \NrunsNone{} runs, and the linear program certifies that the survivors of \NrunsCert{} more runs are cheapest under no linear cost. In the one remaining run, \LpWinN{} configurations are cheapest only under costs that price a tenfold increase in latency at less than \LpPrice{} percentage points of false positive rate or miss; none of the \LpRefN{} reference scenarios selects them, and they do not recur in the other two samples of the same arm. The judges are therefore excluded in \NrunsNoWin{} of \NjudgeRuns{} runs once the threshold grid of the pool meets the coverage requirement of Section~\ref{sec:coverage}.

\paragraph{Resources.} The local judge occupies \QwenRSS\,GB resident and takes \QwenLatOne\,s per flow on one thread, five to six orders of magnitude above the latency of the pool, and it fits no memory budget of Figure~\ref{fig:gateway}b. Modeled on the two boards, it spends \EnQwenFour\,J and \EnQwenFive\,J per flow, about four orders of magnitude more than any trained configuration under ONNX Runtime (Figure~\ref{fig:energy}a). Hosting the judge moves this computation off the gateway, but each request carries \JevReqZero\,KB to \JevReqFive\,KB upstream per flow, against \RawBytes\ bytes of raw features, and its uplink alone over Wi-Fi or LTE~\cite{huang2012lte} costs the gateway more energy per flow than any trained configuration.

\section{Discussion and Threats to Validity}\label{sec:threats}

This section first asks whether a regime map transfers to another domain and how calibration changes it, and then discusses the scope of the map and the threats to its validity.

\subsection{A Second Domain does not Inherit the Map}
\label{sec:transfer}
On NF-ToN-IoT-v3 the mechanism carries over but the map changes. Binary detectors again detect minority attacks better than fine-grained ones in all six
families (miss \TonBinMiss{} against \TonMcMiss), and the leaderboard model is
cheapest in \TonLB\% of scenarios. Configuration costs correlate with
UNSW-NB15 at Spearman $\rho$ between \SpearLo{} and \SpearHi{} per axis (\SpearTotal{} for the total with equal weights). But the domain is far easier to type (fine-grained
typing recall \TonMcType{} against \UnswMcType), and its map at $\delta=0.2$
is \TonBin\% binary, \TonFam\% family-level, \TonMC\% nine-class and \TonCas\%
cascade. The two domains pick the same granularity in \XdGran\% of scenarios,
the same model family in \XdFam\% and the same configuration in \XdCfg\%.

The third domain repeats the pattern more sharply. On NF-BoT-IoT-v3, where
benign flows are \BotBenignPct\% of traffic, binary detectors win
\BotBin\% of scenarios and family-level detectors \BotFam\% under batch
latency. At one flow per call under ONNX Runtime the family-level share is
\BotGwFamOrtOne\%, and the binary share is \BotGwBinMax\% under every
latency definition and memory budget. The leaderboard model wins
\BotLB\% of scenarios in every setting. Its configuration costs correlate with
UNSW-NB15 at $\rho$ between \XdUBspearLo{} and \XdUBspearHi{} per axis, and the two agree
on granularity in \XdUBgran\% of scenarios; the two IoT domains agree in
\XdTBgran\%. Binary detectors detect minority attacks better than
fine-grained ones in \BotBinBetter{} of the six families here rather than in
all six. A regime map is therefore specific to its domain; only the conclusions that hold in all three domains transfer.

\subsection{Calibration}
Calibration changes the shares of the map, in a direction that depends on the split. Isotonic calibration per class, fitted on SELECT, lowers EVAL ECE from \EceRaw{}
to \EceIso{} over five seeds on the publisher split and from \EceRawR{} to
\EceIsoR{} on three resplits, and raises fine-grained typing recall at
$\FPR\le0.05$ from \CalMcType{} to \CalMcTypeIso. Its effect on the map depends
on the split. When the calibrator's latency is not charged, the family-level
share moves from \CalRawFam\% to \CalZeroFam\% on the publisher split and from
\CalRawFamR\% to \CalZeroFamR\% on the resplits. Charging the calibrator's
own latency (\CalibMs\,ms per flow at batch throughput, a sixth of the
model's) drops the family-level share to \CalLatFam\% and \CalLatFamR\% and
raises the binary share to \CalLatBin\% and \CalLatBinR\%. Isotonic
regression's step output also coarsens the threshold grid: on one resplit the
best fine-grained detection recall at $\FPR\le0.05$ falls from \CalDetRaw{} to
\CalDetIso{}, and on the other two it rises. The leaderboard model is
cheapest in at most \CalLBmax\% of scenarios in any calibrated or
uncalibrated variant.

\subsection{Scope and Threats to Validity}\label{sec:scope}

\paragraph{What the map is for.}
The map does not prescribe a granularity. Instead, it shows a practitioner which of their own facts decide the question: how many flows the gateway classifies per
call, how much memory the detector may hold, and how they price triage
relative to false alarms. In our pools, batch serving with latency weighted
favors binary screeners; serving one flow per call favors a small typing model; a
tight memory budget favors whichever typing model fits; and no setting
favors the model that tops the leaderboard. Only the verdict of the weight-free exclusion test (Section~\ref{sec:dominance}) is independent of these facts: the judges we test, a hosted decision model and a local language model, are not candidates, apart from the one case of limited sampling resolution in Section~\ref{sec:judge}.

\paragraph{Hardware.}
The gateway maps of Section~\ref{sec:gateway} are measured on one thread of a
laptop core. The quantities that drive them are ratios within one machine
(cost per call against work per flow, and model size against budget), and the
two Raspberry~Pi boards of Section~\ref{sec:energy} preserve them: served one
flow per call under ONNX Runtime with the boards' own latencies, binary
detectors win \EnOneBinUFour\% of UNSW-NB15 scenarios on the Pi~4B and
\EnOneBinUFive\% on the Pi~5 (\GwUOrtOneBin\% on the laptop core), and
\EnOneBinTFour\% and \EnOneBinTFive\% of NF-ToN-IoT-v3 scenarios
(\GwTOrtOneBin\%), and family-level
detectors win \EnOneFamULo--\EnOneFamUHi\% and \EnOneFamTLo--\EnOneFamTHi\%.
Absolute latencies and the batch size at which the binary share recovers do
not transfer between machines; the ONNX Runtime columns show that the latter
moves by a factor of two between runtimes on the same core. For the smallest models, the change in resident memory is below the resolution of a process's peak memory reading. 

The energy figures of Section~\ref{sec:energy} are measured on one Pi~4B and one Pi~5 with one ONNX Runtime build (1.31.1; 1.30.0 on the laptop) and the models of one training seed; on the Pi~4B the board time of the UNSW-NB15 preprocessing transformer is scaled from the measured NF-ToN-IoT-v3 transformer. The battery-life shares assume the board stays powered at its idle draw between flows; a duty-cycled node spends less at idle, which raises the detector's share.

\paragraph{Footprint attribution.}
The footprint of each configuration is measured on the models of three
training seeds per domain and, for the two remaining UNSW-NB15 seeds, taken
from seed 42; the ONNX Runtime latencies come from the models of seed 42 throughout.
Serialized size varies by at most \SizeCVmax\% across seeds, and the
conclusions drawn from the columns at one flow per call are unchanged under four
independent timing repeats. The column at 1{,}024 flows per call is the one sensitive to
the attribution.

\paragraph{Scope of the judge result.}
The negative result is scoped to raw flow features presented zero-shot or
with up to five examples per class; to one hosted model pinned at one
version; to one 1.5-billion-parameter
general-purpose language model read from its next-token distribution; and,
for the gateway figures, to CPU execution of the local judge. The
latency of the hosted judge varies across measurements by up to a factor of
1.6; the dominance and budget verdicts do not depend on the latency axis.

\paragraph{Datasets.}
UNSW-NB15 is a 2015 testbed capture and NF-ToN-IoT-v3 a flow conversion of a
2020 IoT testbed. Neither contains post-quantum handshakes or current device
populations, and both have known artifacts~\cite{apruzzese2023sok}.
NF-BoT-IoT-v3 is almost entirely attack traffic, which makes its
false positive axis coarse. The three domains agree on the conclusions we
call stable and disagree on the map.

\section{Conclusion}
\label{sec:conclusion}
The energy-aware framework of this paper shows that the answer to the
granularity selection problem depends on the deployment. Whether an IoT
gateway's intrusion detector should output a binary alarm, an attack family, or
an attack class is set by how the gateway serves flows, how much memory it can
spare, and how its operator prices triage, and on a battery-powered gateway the
detector's energy cost can be read from latency. Once a
board's idle power and the added power of a few configurations spanning the
model families are known, the latency-based energy model infers energy per
flow from latency per flow within \EnPropErrFour\% and \EnPropErrFive\% on a
Raspberry~Pi~4B and a Pi~5. How the gateway
serves flows and how much memory it can spare move the cost scenario map by
tens of percentage points: binary detectors win under batch throughput, and
small typing models win when each flow is served alone, which is the regime
that IoT arrival rates and verdict deadlines impose.

This study has revealed that for the tested environments the macro-F1 leaderboard model is the cheapest configuration in at most \GwLBmaxUone\% of scenarios. Binary, family-level and fine-grained
detectors all remain on the Pareto front. Once the threshold grid reaches
the ends of the cost axes, the weight-free exclusion test excludes the two
judges we test, hosted or local, in \NrunsNoWin{} of \NjudgeRuns{} runs. A
practitioner can therefore choose the granularity from the gateway's specific
serving mode, memory budget and cost prior, with the pool, the energy model
and the exclusion test of this paper, instead of taking it from the benchmark
ranking.

On a battery-powered gateway, a budget on the power the detector adds is a
third deployment parameter: a tight budget at 1{,}000 flows/s removes the
boosted fine-grained models, and the typing models that remain keep their
share of the map. The same choice sets how much of the operating life the
detector takes: at 1{,}000 flows/s, a fine-grained XGBoost detector takes
\EnLifeXgbFine\% and \EnLifeXgbFineFive\% of the battery life of a
Raspberry~Pi~4B and a Pi~5 with the board awake, and binary logistic
regression \EnLifeLrBin\% and \EnLifeLrBinFive\%.

\begin{acks}
This work was supported in part by the Australian Research Council (ARC) under the Discovery Projects Scheme under Grant No. DP260101229.
\end{acks}

\section*{Declaration of Contribution}
H. Han: detailed research, simulation and experiments, data analysis, and manuscript writing. S. Xu: project discussion, data analysis, manuscript review and editing. T. Liu: project discussion, manuscript review and editing. Y-C. Tian: supervision, manuscript review and editing, fund acquisition, project management. C. Zhou: project discussion, manuscript review. 

\section*{Declaration of Generative AI Use}
Generative AI tools were used only to improve the readability and language of
this manuscript, on text drafted by the authors. Every AI-assisted passage was
reviewed by the authors, who revised it where needed and take full responsibility
for the content of the published article. AI tools were not used in the conduct
of the research reported here---for study design, data collection or analysis,
model implementation, code, or figures.

\section*{Data and Code Availability}
An interactive companion page,
\url{https://huggingface.co/spaces/ictrun/iot-ids-granularity}, recomputes the
regime maps under batch throughput and under gateway serving modes, memory
budgets, arrival rates and power budgets (Sections~\ref{sec:regime}
and~\ref{sec:gateway}), the cheapest configuration under user-chosen cost
weights, and the latency-based energy model of
Proposition~\ref{prop:energy}. The measured configuration pools, the gateway
and board measurements, and the code that computes these results are
distributed with the page.

\bibliographystyle{ACM-Reference-Format}
\bibliography{refs}

\appendix
\section{Cost Model Variants}\label{app:variants}
\begin{figure}[t]
\centering
\includegraphics[width=\linewidth]{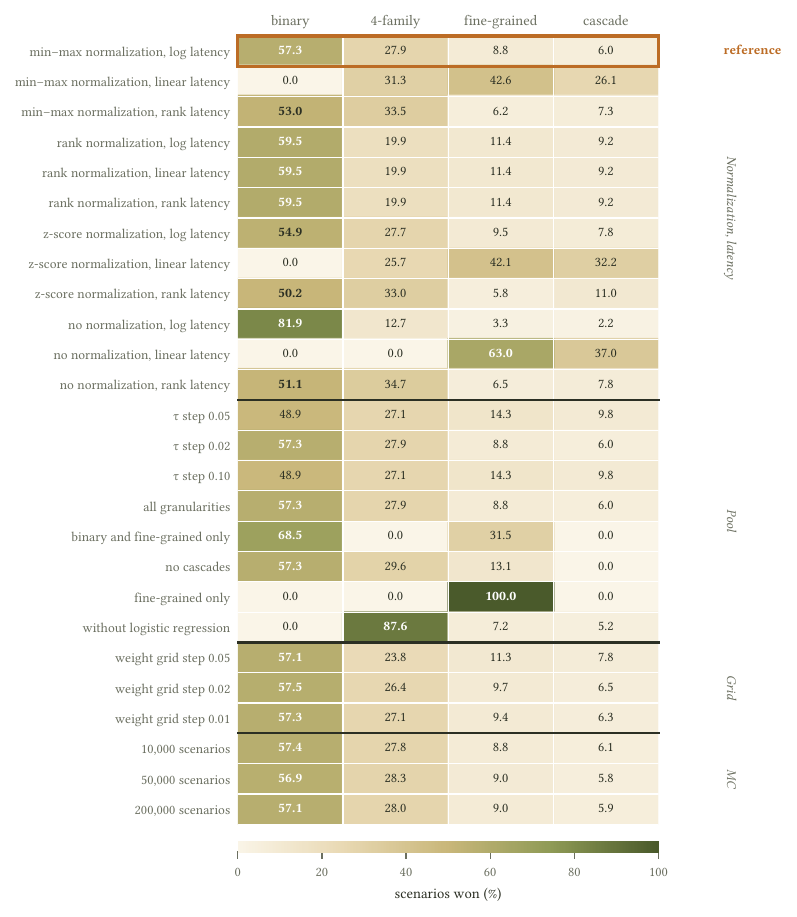}
\Description{Heatmap with one row per cost model variant and one column per granularity (binary, family-level, fine-grained, cascade), giving the share of scenarios won in percent. Rows are grouped by the component varied: normalization and latency transform, pool, weight grid, and number of scenarios. The reference row is outlined; most variants keep a binary share near 50 to 60 percent, while linear latency and the restricted pools move the shares substantially.}
\caption{Share of scenarios (\%) won by each granularity under the \NVariants{}
cost model variants at $\delta=0.2$ on UNSW-NB15, seed 42. The outlined row is
the reference model. Rows are grouped by the component varied.}
\label{fig:variants}
\end{figure}

Table~\ref{tab:variants} lists all \NVariants{} variants of the reference cost
model and the resulting shares at $\delta=0.2$ on UNSW-NB15, seed 42;
Figure~\ref{fig:variants} shows the same shares as a heatmap.

\begin{table}[ht]
\caption{Share of scenarios (\%) under each cost model variant. The reference
is min--max normalization with $\log_{10}$ latency on the full pool. Each row
uses its own draw of scenarios, so rows that repeat the reference differ from it
and from Table~\ref{tab:delta} by Monte Carlo error only.}
\label{tab:variants}
\small
\begin{tabular}{lccccc}
\toprule
Variant & binary & 4-family & fine-grained & cascade & leaderboard best \\
\midrule
min--max normalization, log latency & 57.3 & 27.9 & 8.8 & 6.0 & 0.58 \\
min--max normalization, linear latency & 0.0 & 31.3 & 42.6 & 26.1 & 0.94 \\
min--max normalization, rank latency & 53.0 & 33.5 & 6.2 & 7.3 & 0.26 \\
rank normalization, log latency & 59.5 & 19.9 & 11.4 & 9.2 & 0.00 \\
rank normalization, linear latency & 59.5 & 19.9 & 11.4 & 9.2 & 0.00 \\
rank normalization, rank latency & 59.5 & 19.9 & 11.4 & 9.2 & 0.00 \\
z-score normalization, log latency & 54.9 & 27.7 & 9.5 & 7.8 & 2.92 \\
z-score normalization, linear latency & 0.0 & 25.7 & 42.1 & 32.2 & 4.23 \\
z-score normalization, rank latency & 50.2 & 33.0 & 5.8 & 11.0 & 1.26 \\
no normalization, log latency & 81.9 & 12.7 & 3.3 & 2.2 & 0.22 \\
no normalization, linear latency & 0.0 & 0.0 & 63.0 & 37.0 & 4.60 \\
no normalization, rank latency & 51.1 & 34.7 & 6.5 & 7.8 & 0.26 \\
$\tau$ step 0.05 & 48.9 & 27.1 & 14.3 & 9.8 & 5.14 \\
$\tau$ step 0.02 & 57.3 & 27.9 & 8.8 & 6.0 & 0.58 \\
$\tau$ step 0.10 & 48.9 & 27.1 & 14.3 & 9.8 & 5.14 \\
all granularities & 57.3 & 27.9 & 8.8 & 6.0 & 0.58 \\
binary and fine-grained only & 68.5 & 0.0 & 31.5 & 0.0 & 2.94 \\
no cascades & 57.3 & 29.6 & 13.1 & 0.0 & 1.68 \\
fine-grained only & 0.0 & 0.0 & 100.0 & 0.0 & 2.23 \\
without logistic regression & 0.0 & 87.6 & 7.2 & 5.2 & 0.50 \\
weight grid step 0.05 & 57.1 & 23.8 & 11.3 & 7.8 & 1.30 \\
weight grid step 0.02 & 57.5 & 26.4 & 9.7 & 6.5 & 0.68 \\
weight grid step 0.01 & 57.3 & 27.1 & 9.4 & 6.3 & 0.68 \\
10{,}000 scenarios & 57.4 & 27.8 & 8.8 & 6.1 & 0.52 \\
50{,}000 scenarios & 56.9 & 28.3 & 9.0 & 5.8 & 0.64 \\
200{,}000 scenarios & 57.1 & 28.0 & 9.0 & 5.9 & 0.61 \\
\bottomrule
\end{tabular}

\end{table}

\section{Smaller Variants}\label{app:slim}
Table~\ref{tab:slim} gives the footprint of the smaller variants and the
budget map with and without them, at one flow per call under ONNX Runtime,
seed 42.
\begin{table}[ht]
\caption{Budget regime map (\%) with the reference pool alone and with the
smaller variants added; ``variant wins'' is the share of scenarios won by a
variant.}
\label{tab:slim}
\footnotesize
\begin{tabular}{llllccccc}
\toprule
Domain & budget & pool & $n$ & binary & 4-family & fine-grained & cascade & variant wins \\
\midrule
UNSW-NB15 & none & reference & 990 & 0.0 & 81.3 & 15.2 & 3.5 & 0.0 \\
 & none & reference + variants & 2640 & 0.8 & 83.2 & 12.1 & 3.8 & 23.4 \\
 & 16 MB & reference & 825 & 0.0 & 81.3 & 15.2 & 3.5 & 0.0 \\
 & 16 MB & reference + variants & 2361 & 0.8 & 83.2 & 12.1 & 3.8 & 23.4 \\
 & 4 MB & reference & 657 & 0.0 & 88.7 & 11.3 & 0.0 & 0.0 \\
 & 4 MB & reference + variants & 1974 & 0.8 & 78.5 & 16.7 & 4.0 & 22.6 \\
 & 1 MB & reference & 489 & 0.0 & 87.9 & 12.1 & 0.0 & 0.0 \\
 & 1 MB & reference + variants & 1473 & 1.0 & 83.8 & 15.2 & 0.0 & 18.1 \\
NF-ToN-IoT-v3 & none & reference & 990 & 1.1 & 39.9 & 46.5 & 12.5 & 0.0 \\
 & none & reference + variants & 2640 & 0.0 & 18.5 & 73.3 & 8.2 & 99.3 \\
 & 16 MB & reference & 825 & 1.1 & 38.6 & 46.6 & 13.8 & 0.0 \\
 & 16 MB & reference + variants & 2145 & 0.0 & 22.6 & 64.9 & 12.5 & 99.8 \\
 & 4 MB & reference & 708 & 1.1 & 48.5 & 49.8 & 0.6 & 0.0 \\
 & 4 MB & reference + variants & 1971 & 0.0 & 22.6 & 64.9 & 12.5 & 100.0 \\
 & 1 MB & reference & 381 & 6.7 & 0.4 & 92.9 & 0.0 & 0.0 \\
 & 1 MB & reference + variants & 1311 & 0.0 & 26.6 & 72.6 & 0.7 & 100.0 \\
\bottomrule
\end{tabular}

\end{table}

\section{Composition of the Pareto Front}\label{app:front}
\begin{figure}[ht]
\centering
\includegraphics[width=\linewidth]{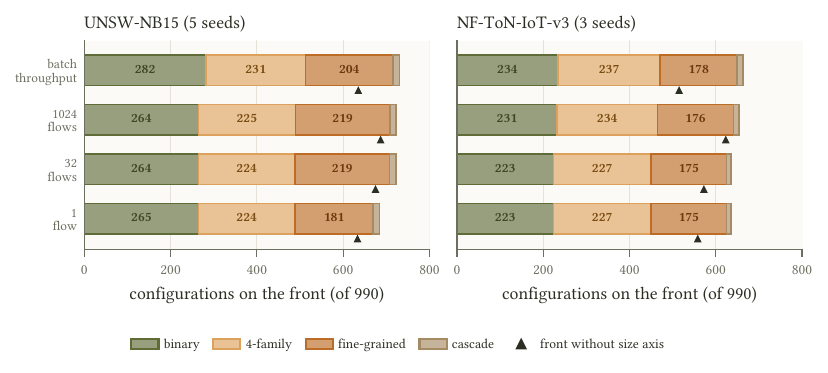}
\Description{Horizontal stacked bar charts of the number of configurations on the Pareto front with serialized size as a fifth axis, out of 990, by granularity, for batch throughput and for 1,024, 32 and 1 flows per call, on UNSW-NB15 and NF-ToN-IoT-v3. Every bar contains binary, family-level, fine-grained and cascade members, and triangles mark the slightly smaller front without the size axis.}
\caption{Composition of the Pareto front with serialized size as a fifth axis,
by granularity, for the pool's batch throughput latency and for the gateway
latency per flow at 1{,}024, 32 and 1 flows per call in the Python stack. Bars
count configurations of the 990-configuration pool, mean over training seeds
(5 for UNSW-NB15, 3 for NF-ToN-IoT-v3); triangles mark the size of the
front without the size axis.}
\label{fig:front}
\end{figure}

Figure~\ref{fig:front} gives the composition of the Pareto front by granularity for each latency definition, with and without serialized size as a fifth axis.

\section{Few-Shot Curve}\label{app:shots}
Weighted detection AUC, detection recall and typing recall at $\FPR\le0.05$ of
the hosted judge on UNSW-NB15 with $k$ labeled examples per class, mean $\pm$
sd over 3 sampling seeds: $k=0$: \ShotZAUC, \ShotZDet, \ShotZType; $k=1$:
\ShotOAUC, \ShotODet, \ShotOType; $k=3$: \ShotTAUC, \ShotTDet, \ShotTType;
$k=5$: \ShotFAUC, \ShotFDet, \ShotFType.

\end{document}